\documentclass[twocolumn]{aastex701}
\usepackage{hyperref}
\usepackage{graphicx}
\usepackage{amsmath}
\usepackage{natbib}
\usepackage{pdflscape}
\makeatletter
\let\catalog@rotate\LS@rot
\let\LS@rot\@undefined
\newcommand{\atlascontinuedcaption}[2]{%
	\addtocounter{figure}{-1}%
	\renewcommand{\thefigure}{\ref{#1} (continued)}%
	\renewcommand{\theHfigure}{\arabic{figure}.continued}%
	\caption{#2}%
}
\makeatother
\newcommand{\ye}{Y_{\rm E}}
\newcommand{\je}{J_{\rm E}}
\newcommand{\he}{H_{\rm E}}
\graphicspath{{figures/}}
\shorttitle{Late-type brown dwarfs in Euclid DR1}
\shortauthors{Kiwy}

\begin{document}
	\title{A Search for Late-type Brown Dwarfs in Euclid DR1-Foundation: A Follow-up to the Quick Data Release 1 Study}
	\author[0000-0001-8662-1622]{Frank Kiwy}
	\affiliation{The Ultracool Surveys, Luxembourg}
	\email{frank.kiwy@outlook.com}

	\begin{abstract}
		The photometric and spectroscopic search for mid-to-late T dwarfs conducted by Kiwy et al. using the Euclid Quick Data Release 1 (Q1) is extended to the DR1-Foundation Wide and Deep surveys. The original near-infrared color selection is retained, while the refined photometric and morphological criteria are adapted to the DR1-Foundation data. From 100,527 Wide and 3,376 Deep sources, 94,334 and 3,116 Near-Infrared Spectrometer and Photometer red-grism spectra were obtained, respectively. Automated template matching followed by visual inspection yielded 319 plausible T-dwarf candidates and 80 sources with inconclusive spectra after accounting for three Wide--Deep duplicates. Among the plausible candidates, 87 have provisional adopted spectral types of T6--T9. A subset of 38 particularly promising late-T candidates was identified. For 21 of the 38, no previous brown-dwarf report was identified in the literature and proper-motion searches. Both the proposed associations with known objects and the potential novelty of these 21 candidates require verification. The available Q1 and DR1 spectra of the 15 published Q1 candidates are compared using the same fitting procedure, and 16 combined blue- and red-grism spectra are examined. Photometric distances are estimated for 316 plausible candidates using the Euclid $\je$-band absolute magnitude--spectral type relation. Six have nominal distances below 20 pc, while the promising late-T sample spans approximately 24--140 pc. All spectral classifications and photometric distances are preliminary. A candidate catalog and spectral and image atlases facilitate independent follow-up.
	\end{abstract}

	\section{Introduction}\label{sec:intro}

	The identification of cool brown dwarfs provides important constraints on substellar evolution and the population of low-mass objects in the solar neighborhood \citep{Kirkpatrick2021,Kirkpatrick2024}. Late-T dwarfs are intrinsically faint, particularly at optical wavelengths, and their near-infrared (NIR) spectra exhibit characteristic absorption features primarily due to water vapor and methane \citep{Kirkpatrick2005,Burgasser+2006}. Large-area infrared surveys have substantially expanded the known T-dwarf population (e.g. \citealt{Kirkpatrick2011,Burningham2013,Schneider2026}). Obtaining sufficiently high-quality spectra of the faintest candidates remains challenging, motivating complementary photometric approaches to their characterization \citep{Meisner2020a,Meisner2020b}.

	The Euclid mission offers an opportunity to complement these surveys by combining deep optical and NIR imaging with slitless NIR spectroscopy. Its Visual Imager (VIS) and Near-Infrared Spectrometer and Photometer (NISP) provide complementary data for identifying cool, compact sources and examining their spectral energy distributions \citep{EuclidVIS+2025,EuclidNISP+2025}. In particular, the NISP red-grism spectra encompass the flux maxima and broad water and methane absorption features that distinguish T dwarfs from many other sources \citep{Burgasser+2006}.

	In the previous study \citep{Kiwy2026} of Euclid Quick Data Release 1 (Q1; \citealt{EuclidQ1+2026}), 15 mid-to-late T-dwarf candidates were identified by selecting sources in the $\ye-\je$ versus $\je-\he$ color space and examining their NISP spectra. No previous literature counterparts were identified for eight of these candidates. Refined selection criteria were also proposed that retained all 15 candidates while substantially reducing the photometrically selected sample. The release of DR1-Foundation, which covers approximately $1900~\mathrm{deg}^2$ of the Wide Survey and includes multiple observations of the Deep Fields \citep{EuclidDR1Overview+2026,EuclidSurveysDR1+2026}, allows these principles to be applied to a much larger data set.

	Several studies have demonstrated the potential of Euclid photometry and spectroscopy for identifying and characterizing ultracool dwarfs. Initial investigations based on Q1 data employed photometric and spectroscopic selection methods \citep{Zerjal2026,Mohandasan2026,DominguezTagle2025}, including unsupervised clustering to identify characteristic spectral morphologies in low-S/N spectra \citep{Vitas2026}. The larger sky coverage of DR1 has enabled more extensive spectroscopic searches \citep{ZhengGu2026,DominguezTagle2026} and complementary photometric investigations. In particular, \citet{ZerjalDR12026} identified 1,487 and 1,423 T-dwarf candidates in the Wide and Deep surveys, respectively, using Gaussian mixture models applied to Euclid optical and NIR colors. Other studies have explored the complementarity of Euclid Q1 and early LSST photometry \citep{Honaker2026}, investigated ultracool dwarfs in the region of the Blanco 1 open cluster \citep{Martin2026}, and searched for cool companions to white dwarfs \citep{Chen2026,PerezCouto2026}. The characterization of the resolved wide L/T-transition binary Euclid J1807+66AB using Euclid and ground-based spectroscopy \citep{MunozTorres2026} further illustrates the potential of Euclid for investigating individual substellar systems.

	The primary aim of this study is to extend the Q1 search to DR1-Foundation while preserving the original methodology as closely as possible. Optimizing the selection for maximum completeness is beyond its scope. Differences in the available data, the size of the sample, and the prevalence of flagged and low-S/N spectra motivate several changes to the earlier methodology.

	The photometric selection is described in Section~\ref{sec:selection} and the spectroscopic validation in Section~\ref{sec:spectra}. Section~\ref{sec:sample} presents the resulting sample and its comparison with Q1 and the literature. The promising late-T candidates are examined in Section~\ref{sec:late}. Section~\ref{sec:blue-red} presents the combined blue- and red-grism analysis, and Section~\ref{sec:distances} describes the photometric distance estimates. The limitations and implications of the study are discussed in Section~\ref{sec:discussion}, and the findings are summarized in Section~\ref{sec:conclusions}.

	\section{Photometric Selection}\label{sec:selection}

	\subsection{Euclid DR1-Foundation Data}

	The data were drawn from Euclid DR1-Foundation \citep{EuclidDR1ESA2026}, using the Wide and Deep MERge (MER) catalogs \citep{EuclidDR1Wide2026,EuclidDR1Deep2026,EuclidDR1MERProcessing+2026}. Both catalogs combine measurements from VIS and the NISP $\ye$, $\je$, and $\he$ images. The Q1 calibration and processing procedures were updated for DR1 \citep{EuclidMER+2026,EuclidDR1Overview+2026,EuclidDR1Supplement2026}. The MER catalogs, images, and NISP blue- and red-grism spectra were obtained from the ESA Euclid Science Archive. The Wide and Deep samples were initially processed separately.

	As in the Q1 study \citep{Kiwy2026}, NIR magnitudes were derived from the T-PHOT template-fitting fluxes, and VIS magnitudes, where available, from the point-spread-function (PSF) fitting fluxes \citep{Merlin2015,Merlin2016,EuclidDR1MERPhotometryDPDD+2026}. For a flux density $f_\nu$ expressed in $\mu$Jy, the AB magnitude is
	\begin{equation}
		m_{\rm AB}=23.9-2.5\log_{10}(f_\nu/\mu\mathrm{Jy})
	\end{equation}
	For positive fluxes with formal uncertainty $\sigma_f$, the magnitude uncertainty is $2.5\sigma_f/(f_\nu\ln10)$. A VIS detection is not required, since cool T dwarfs can be very faint or undetectable at optical wavelengths. VIS measurements are retained for characterization rather than color selection.

	\subsection{Color and Quality Criteria}

	In the Q1 study \citep{Kiwy2026}, the region of the NIR color--color diagram favored by mid-to-late T dwarfs was identified using synthetic Euclid photometry \citep[Zenodo data set, version 2.0.0]{SanghiData+2024}. The selection region is retained without modification:
	\begin{equation}
		0.1 < \ye-\je < 0.9,\qquad \je-\he < -0.1
	\end{equation}
	The blue $\je-\he$ colors are consistent with absorption in the NIR spectra of T dwarfs, although these colors alone do not establish the nature of individual sources.

	The initial Q1 color and magnitude cuts produced 38,845 sources. Following spectroscopic validation, the refined selection presented in Section 5 of \citet{Kiwy2026} reduced that pool to 11,302 while retaining the 15 published candidates. For DR1 those refined criteria are used as the starting point, with the modifications summarized in Table~\ref{tab:cuts}.

	\begin{deluxetable*}{lccc}
		\tablecaption{Comparison of the Refined Q1 and DR1-Foundation Selection Criteria\label{tab:cuts}}
		\tablehead{\colhead{Parameter} & \colhead{Q1 (refined)} & \colhead{DR1 Wide} & \colhead{DR1 Deep}}
		\startdata
		$\ye-\je$ (mag) & $0.1$--$0.9$ & same & same \\
		$\je-\he$ (mag) & $<-0.1$ & same & same \\
		Magnitude limit (AB) & $\ye,\je,\he<23.0$ & $\he<23.0$ & $\he<23.5$ \\
		S/N ($\ye,\je,\he$) & $>24,32,24$ & same & same \\
		Positive NIR fluxes & required & required & required \\
		Detection quality flag & 0 & 0 & 0 \\
		Spurious probability & $<0.2$ & same & same \\
		Ellipticity & $<0.5$ & same & same \\
		$\mu_{\max}-m$ (mag arcsec$^{-2}$) & $-3.1$ to $-0.9$ & $-3.2$ to $-0.8$ & $-3.2$ to $-0.8$ \\
		FWHM (arcsec) & $1.0$--$1.5$ & not restricted & not restricted \\
		Gaia counterpart & not required to be absent & excluded & excluded \\
		\enddata
		\tablecomments{The MER column definitions follow \citet{EuclidDR1CatalogDPDD+2026}. The Q1 column refers to the refined selection in Table 6 of \citet{Kiwy2026}, not the original 38,845-source selection. All DR1 NIR flux uncertainties must be positive. Color inequalities are strict; the DR1 compactness bounds are inclusive. FWHM measurements are retained for diagnostic purposes.}
	\end{deluxetable*}

	Unlike Q1, the DR1 selection excludes sources with a non-null Gaia counterpart in the MER catalog by requiring \texttt{GAIA\_ID} to be null \citep{Gaia+2016,GaiaDR3+2023,EuclidDR1CatalogDPDD+2026}. The optical faintness of mid-to-late T dwarfs makes the majority of Gaia-associated sources unlikely targets of this search \citep{Cooper2024}. This restriction also removes some genuine, relatively bright nearby brown dwarfs; it is therefore a choice of sample definition and not a universal criterion for identifying T dwarfs.

	The range of the compactness parameter $\mu_{\max}-m$ was slightly broadened. This parameter measures the difference between peak surface brightness and total magnitude in the MER catalog. In Q1, the 15 candidates exhibited measured FWHM values between $1.17\arcsec$ and $1.39\arcsec$, and the refined selection adopted an interval of $1.0\arcsec$--$1.5\arcsec$ \citep{Kiwy2026}. This restriction was removed to avoid excluding potentially genuine brown dwarfs solely on the basis of their measured image width, while the compactness and ellipticity criteria were retained. Applying the original FWHM restriction retrospectively would have excluded three of the 288 plausible Wide observations and ten of the 34 plausible Deep observations. Across all plausible Wide and Deep observations, the respective FWHM ranges are $1.10\arcsec$--$1.70\arcsec$ and $0.74\arcsec$--$1.76\arcsec$. These changes reduce the risk of losing compact sources, although they may admit additional contaminants. Direct images provide an additional check of source morphology. The potential incompleteness introduced by restrictive morphology and detection-quality criteria is illustrated by \citet{ZerjalDR12026}, who recovered only eight of the 15 published Q1 T-dwarf candidates under their corresponding criteria.

	Finally, the limiting magnitude of 23 AB mag in each NISP band was replaced with a limit in $\he$ alone. The flux and S/N requirements in all three NIR bands are retained, ensuring meaningful colors without imposing an additional magnitude boundary in $\ye$ or $\je$. To take advantage of the greater depth of the stacked Deep Survey observations, the adopted $\he$-band magnitude limit was extended from 23.0 to 23.5 mag. These limits define the sample selection and do not represent the detection limits of the surveys. All other selection criteria are identical between the two surveys.

	The resulting photometric selections contain 100,527 Wide and 3,376 Deep sources. These numbers refer to catalog entries, not necessarily different astronomical objects.

	\section{Spectroscopic Validation}\label{sec:spectra}

	\subsection{Retrieval and Template Matching}

	The one-dimensional NISP red-grism spectra associated with the selected MER identifiers were retrieved from the ESA Euclid Science Archive. Each spectrum combines the individual spectral extractions from the contributing exposures and includes flux densities, statistical uncertainties, and quality flags for each wavelength bin \citep{EuclidDR1SpectraDPDD+2026,EuclidDR1SIRCalibration+2026}. Spectra were obtained for 94,334 Wide and 3,116 Deep sources. Retrieval failures and spectra that could not be fitted successfully were recorded separately from candidates rejected during visual inspection.

	The \texttt{Euclid\_tools} package \citep{Kiwy2025} was used to access the spectral templates. The wavelength interval $1.22$--$1.88\,\mu$m used by \citet{Kiwy2026} is adopted, as it avoids the noisier spectral edges and includes the principal NIR diagnostic features of T dwarfs. The spectra are compared to empirical M0--T9 dwarf standards compiled in the SpeX Prism Library Analysis Toolkit \citep{Burgasser+2006,Kirkpatrick+2010,Cushing+2011,Burgasser+2017}. The earlier Q1 work employed cosine similarity in its initial screening and reduced $\chi^2$ for the final comparison of spectral libraries. A single variance-weighted fitting procedure with the Burgasser templates was used throughout the present study to simplify the analysis of the much larger sample. This choice does not imply that reduced $\chi^2$ is always more reliable than cosine similarity at low S/N. Because the template grid contains no Y-dwarf standards, a T9 best fit does not rule out a Y dwarf.

	A more conservative treatment of the spectral quality flags is also adopted. Whereas the original Q1 screening excluded zero-flux pixels but retained flagged measurements, the DR1 fit uses only samples with a zero mask, finite flux and uncertainty, and positive uncertainty. Measurements with finite negative or zero fluxes were retained if they satisfied all other validity criteria. The Euclid spectra are not smoothed prior to fitting. Each template is interpolated to the observed wavelength grid without object-specific spectral resolution matching, and the fits to competing standards use the same set of valid samples.

	For observed flux $F_i$, uncertainty $\sigma_i$, and interpolated template flux $T_i$, the positive multiplicative normalization $a$ is determined by minimizing
	\begin{equation}
		\chi^2(a)=\sum_{i=1}^{N}\frac{(F_i-aT_i)^2}{\sigma_i^2}.
	\end{equation}
	The unconstrained minimum is
	\begin{equation}
		a=\frac{\sum_i F_iT_i/\sigma_i^2}{\sum_i T_i^2/\sigma_i^2};
	\end{equation}
	fits with nonpositive normalizations are not considered. The reduced statistic is $\chi^2_\nu=\chi^2/(N-1)$, where only the normalization is fitted. Each spectral sample was weighted by the inverse of its flux variance. Possible correlations between spectral samples were not taken into account.

	Spectra with a best-fitting T-type standard, at least 50 common valid spectral bins (not independent resolution elements), and $\chi^2_\nu\le20$ were retained. Unlike Q1, there is no separate global spectroscopic S/N threshold of 1 in this initial fit selection. This comparatively permissive criterion requires the subsequent visual assessment. It yielded 3,636 Wide and 167 Deep spectra. All of these spectra were examined.

	\subsection{Visual Inspection and Classification}

	In the second stage, the Euclid spectra and their best-fitting templates were visually inspected. In assessing the plausibility of a T-dwarf classification, the morphology of the $J$- and $H$-band peaks, the absorption between the peaks, and the decline toward longer wavelengths were considered. Particular attention was given to regions containing flagged measurements, since the diagnostically useful portions of the spectrum may be affected even where the unflagged data yield a formally acceptable fit.

	Three outcomes were distinguished: plausible T-dwarf candidates, inconclusive spectra for which a T-dwarf nature could not be assessed reliably, and rejected fits (false positives in the context of this selection). A source may be a plausible T dwarf even if its subtype is poorly constrained.

	Sources with particularly promising late-T morphology were flagged separately. Two illustrative subsets of relatively high-S/N spectra were also selected by eye, without additional quantitative S/N cuts. Appendix~\ref{app:atlases} presents 22 predominantly clean spectra and 31 with flagged regions. The visual-interest flags are not mutually exclusive, so a source can appear in more than one spectral atlas.

	The adopted subtypes are generally the Burgasser best fits, subject to the reviewed exceptions described in Sections~\ref{sec:q1} and \ref{sec:literature}. In contrast to Q1, where the final classifications incorporated a comparison with the \citet{Theissen+2022} templates and the mean of the two inferred types, only the Burgasser templates were used here. Given the limitations of the available spectra and the uncertainties inherent in template fitting, all adopted spectral subtypes should be regarded as provisional.

	\section{Candidate Sample}\label{sec:sample}

	\subsection{Sample Properties}

	Table~\ref{tab:counts} summarizes the progression from photometric selection to visual inspection. Of the 3,803 template-selected spectra, 322 were considered plausible, 80 inconclusive, and 3,401 were rejected. The large fraction of rejected template fits emphasizes why the spectroscopic fit statistic alone does not provide a reliable classification, particularly for low-S/N spectra.

	\begin{deluxetable}{lrr}
		\tablecaption{Candidate Selection by Survey\label{tab:counts}}
		\tablehead{\colhead{Stage} & \colhead{Wide} & \colhead{Deep}}
		\startdata
		Photometric selection & 100,527 & 3,376 \\
		Spectrum retrieved & 94,334 & 3,116 \\
		Successful spectral fit & 75,798 & 2,713 \\
		Template-selected spectra & 3,636 & 167 \\
		Rejected by inspection & 3,273 & 128 \\
		Inconclusive & 75 & 5 \\
		Plausible & 288 & 34 \\
		\enddata
		\tablecomments{Counts are individual survey catalog entries prior to Wide--Deep consolidation. A successful numerical fit need not satisfy the template-selection criteria. Retrieval and fitting failures are not classified as false-positive spectra.}
	\end{deluxetable}

	The retained Wide and Deep candidates were compared within a radius of $2''$. Three mutually unique Wide--Deep pairs were identified, with separations of $0.013''$--$0.052''$. Both observations were retained, and a representative observation was assigned to each merged source based on visual plausibility, photometric availability, common valid spectral coverage, and median pixel S/N, in that order. The consolidation yields 399 unique sources, comprising 319 plausible candidates and 80 inconclusive sources. The plausible population contains 285 Wide-only, 31 Deep-only, and three Wide--Deep sources. Photometry, provisional classifications, available distances, visual-interest flags, and literature associations for all 399 sources are listed in Table~\ref{tab:all-candidates} (Appendix~\ref{app:catalog}).

\begin{figure}[ht!]
		\centering
		\includegraphics[width=\columnwidth]{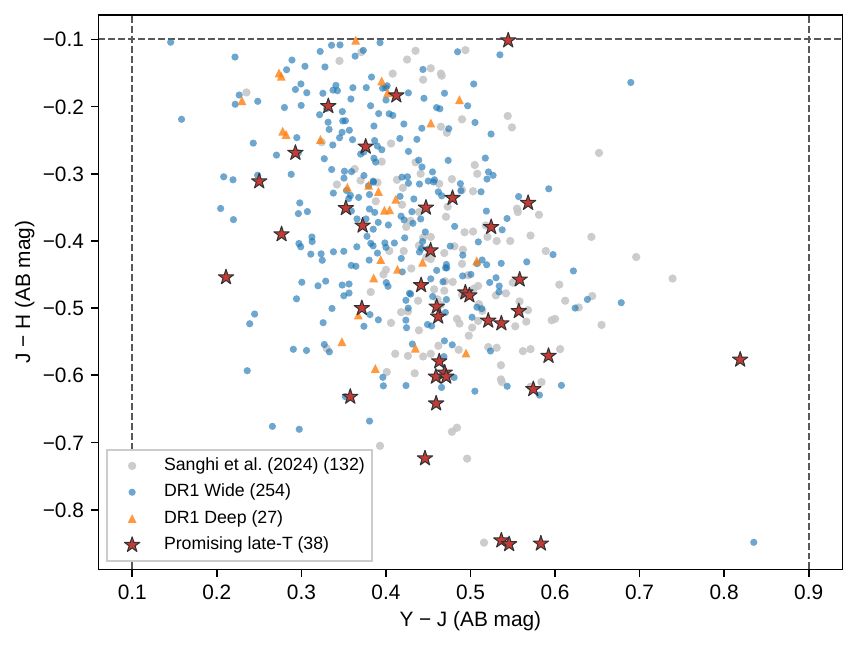}
		\caption{NIR color--color diagram of the 319 plausible candidates. Light-gray dots show the 132 objects in the synthetic Euclid AB photometry data set \citep{SanghiData+2024} that satisfy the same color cuts. Blue dots and orange triangles denote the remaining Wide and Deep candidates, respectively, according to their representative observations; red stars indicate the 38 promising late-T candidates from both surveys. Each Euclid source is plotted once. Dashed lines indicate the adopted Q1 color boundaries. The synthetic photometry provides a reference population rather than a completeness or contamination control sample.}
		\label{fig:colors}
	\end{figure}

	Figure~\ref{fig:colors} shows the NIR colors of the plausible candidates. Their $\je$ magnitudes range from 18.24 to 22.94 mag (median 21.07 mag). For comparison, the 15 Q1 candidates have a median $\je$ magnitude of 20.67 mag. The DR1 candidates have median $\ye-\je$ and $\je-\he$ colors of 0.400 and $-0.363$ mag, respectively. Since the observed color distribution is constrained by the adopted selection criteria, it should not be interpreted as the intrinsic color distribution of the T-dwarf population.

\begin{figure}[ht!]
		\centering
		\includegraphics[width=\columnwidth]{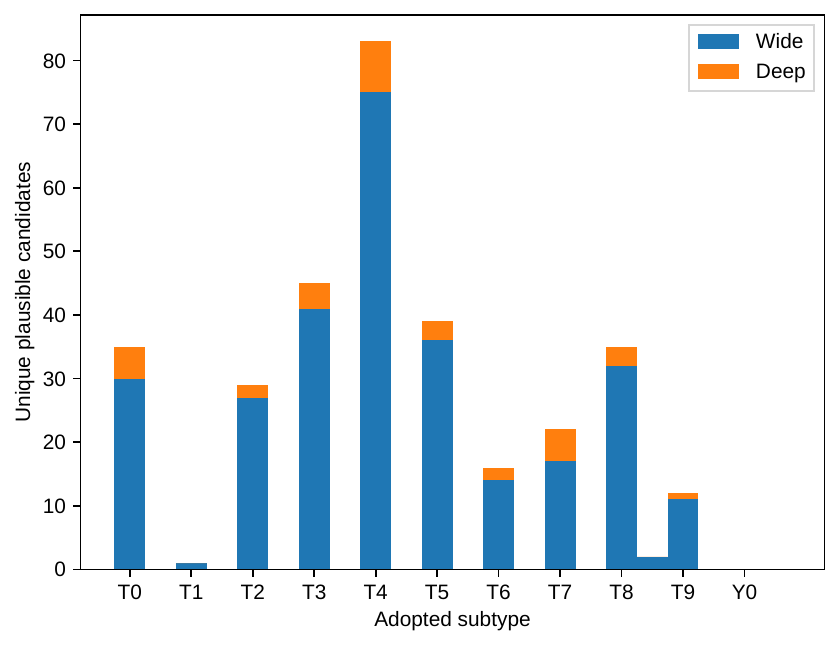}
		\caption{Distribution of provisional adopted spectral subtypes for the 319 plausible candidates. Sources are counted once using their representative survey. The histogram includes five literature-informed subtype decisions (including one T8.5 phototype) and one visual reassessment based on the preferred alternate DR1 spectrum.}
		\label{fig:types}
	\end{figure}

	The distribution of adopted spectral subtypes is shown in Figure~\ref{fig:types}. Although the photometric selection preferentially targets mid-to-late T dwarfs, the provisional classifications span T0--T9. Of the 319 plausible candidates, 87 have an adopted type of T6 or later. The sample also includes 35 T0, one T1, and 29 T2 classifications. The marked excess of T0 over T1 classifications may partly reflect degeneracies in template fitting at the early-T end of the sequence, where the diagnostic molecular features may be less pronounced. This structure is not interpreted as a feature of the underlying substellar population.

	\subsection{Comparison with the Q1 Sample}\label{sec:q1}

	\makeatletter
	\def\fps@table{t!}
	\makeatother
	\begin{deluxetable*}{llcccc}
\tabletypesize{\footnotesize}
\tablecaption{Comparison of Q1 and DR1 Spectral Subtypes\label{tab:q1-dr1-types}}
\tablehead{\colhead{Q1 Name} & \colhead{DR1 Name} & \colhead{Published Q1} & \colhead{Recomputed Q1} & \colhead{DR1 Wide} & \colhead{DR1 Deep}}
\startdata
E0322-2650 & E032253 & T7 & T6 & --- & \textbf{T4} \\
E0328-2749 & E032759 & T4 & T5 & --- & \textbf{T5} \\
E0329-2901 & E032926 & T2 & T2 & --- & \textbf{T4} \\
E0331-2618 & E033118-261859 & T5 & T4 & --- & --- \\
E0331-2725 & E033118 & T4 & T9 & --- & \textbf{T7} \\
E0331-2712 & E033127 & T5 & T9 & --- & \textbf{T7} \\
E0348-5016 & E034825 & T4 & T3 & T6 & \textbf{T3} \\
E0352-4910 & E035232-491059 & T7 & T8 & L9 & T6 \\
E0359-4740 & E035910 & T5 & T4 & --- & T5 \\
E0403-4725 & E040322 & T6 & T6 & T8 & --- \\
E0404-4639 & E040417 & T5 & T4 & \textbf{T3} & L8 \\
E0418-4804 & E041818 & T6 & T6 & T3 & \textbf{T6} \\
E1745+6459 & E174556 & T5 & T4 & --- & T5 \\
E1747+6454 & E174711 & T2 & T2 & --- & T3 \\
E1805+6444 & E180505 & T2 & T2 & --- & T3 \\
\enddata
\tablecomments{Published Q1 subtypes are from \citet{Kiwy2026}. The recomputed Q1 and DR1 columns give best-fitting Burgasser templates from the same fitting procedure. Boldface marks the provisional adopted DR1 subtype for plausible candidates in the retained catalog; unbolded fits are diagnostic, including low-quality or inconclusive spectra and objects outside the selection. Dashes indicate no available fit (no positional counterpart, no RGS product, or no valid fitting samples). DR1 names outside the retained catalog are based on provisional MER counterparts; full coordinate designations are used where the abbreviated name would be ambiguous.}
\end{deluxetable*}

	\makeatletter
	\def\fps@table{tbp}
	\makeatother

	All retained DR1 observations were compared with the 15 candidates published in \citet{Kiwy2026}, using a $2''$ search radius to accommodate differences in astrometric measurements and possible source motion. The DR1 NIR astrometric calibration is described by \citet{EuclidDR1NIRAstrometry+2026}. Nine Q1 candidates have positional counterparts in the retained DR1 sample, comprising three Wide and six Deep observations. All nine separations are below $0.048''$. Eight are classified as plausible in DR1 and one as inconclusive.

	To investigate why the remaining six Q1 candidates were absent, both DR1 MER catalogs were searched within $5''$ of each Q1 position without applying the photometric cuts. Each has a likely positional counterpart within $0.081''$ in at least one survey. E0331$-$2618 fails the Deep compactness criterion; E0352$-$4910 passes the Wide criteria but fails the Deep detection-quality and spurious-probability cuts, while E0359$-$4740 passes both surveys' photometric criteria. Wide spectra were retrieved for the latter two objects during the original processing, but neither spectrum passed the template selection. In the subsequent uniform reanalysis, described below, the Wide spectrum of E0352$-$4910 favors an L9 template, whereas the Wide spectrum of E0359$-$4740 contains no valid fitting samples. The Deep spectrum of E0359$-$4740 gives a T5 best fit but has only 38 common valid samples, below the required 50. E1745+6459 and E1747+6454 fail the Deep detection-quality and spurious-probability criteria; E1805+6444 narrowly fails the $\je-\he<-0.1$ color cut ($\je-\he=-0.097$). The recovery of nine of the 15 Q1 candidates does not measure the completeness of DR1 or of the selection. Positional counterparts remain provisional.

	To examine the reproducibility of the spectral classifications, the current Q1 and DR1 red-grism products were retrieved for all 15 Q1 candidates, independently of the DR1 photometric and spectroscopic selection criteria. There are positional counterparts for all 15 in the Deep catalog and six in the Wide catalog. The closest counterpart in each survey lies within $0.081''$ of its Q1 position; a unique counterpart within $2''$, or a unique counterpart within $0.2''$ when other neighbors were farther away, was retained. All 15 Q1 spectra and 19 DR1 spectra (six Wide and 13 Deep) were obtained. No DR1 red-grism product was identified for E0331$-$2618 or for the Deep counterpart of E0403$-$4725.

	The same Burgasser templates were fitted to valid samples over $1.22$--$1.88\,\mu$m, using the procedure described in Section~\ref{sec:spectra} for both releases, with an independent positive scale factor for each spectrum. For both releases, each spectral bin was additionally required to have at least one contributing exposure (\texttt{NDITH}$>0$). This condition was not explicitly imposed during the original DR1 screening and excluded no additional samples in the present comparison. The 50-sample and template-selection criteria were not imposed for this comparison. Of the 34 retrieved spectra, 33 yielded fits. The ten available fits from the original DR1 template-selected observations were reproduced. The current Q1 archive spectra are not necessarily identical to the locally processed spectra used in the Q1 study.

\begin{figure*}[tp!]
		\centering
		\includegraphics[width=.8\textwidth]{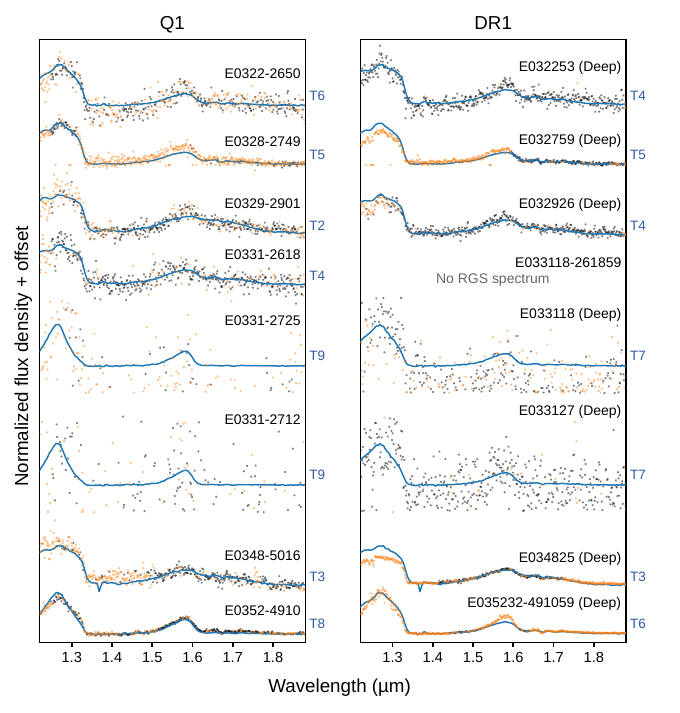}
		\caption{Comparison of Euclid Q1 (left) and DR1 (right) NISP red-grism spectra for the 15 published Q1 candidates, aligned by object in increasing right ascension. The Q1 panel uses the published Q1 designations and the DR1 panel uses the DR1 names from Table~\ref{tab:q1-dr1-types}. The DR1 survey is indicated next to each available spectrum; the displayed spectrum for sources in both surveys was selected by visual assessment. Black and orange dots denote valid and invalid samples, respectively; blue curves denote the independently fitted Burgasser templates. Each spectrum and its template share a normalization based on the fitted template peak over $1.22$--$1.88\,\mu$m. Additive vertical offsets separate objects. Off-scale samples are omitted from the plot. For the particularly noisy Q1 spectra of E0331$-$2725 and E0331$-$2712, only 36 of 106 and 110 of 348 valid samples, respectively, fall within the display range. All valid samples were used in the fits. Subtypes at right are the best-fitting templates in this reanalysis, not necessarily the published Q1 or adopted DR1 subtypes. No DR1 red-grism spectrum was identified for E0331$-$2618. Part 1 of 2 (eight Q1 candidates).}
		\label{fig:q1-dr1}
	\end{figure*}

	Table~\ref{tab:q1-dr1-types} lists the published Q1 subtypes and the recomputed Q1, DR1 Wide, and DR1 Deep best fits, with the provisional adopted DR1 subtype in boldface for plausible retained candidates. Figure~\ref{fig:q1-dr1} compares the original Q1 candidates in both releases.

	For objects observed in both DR1 surveys, the spectrum displaying the clearest diagnostic features was selected by visual inspection, taking into account the distribution of flagged samples and the available spectral coverage. The Deep T3 fit for E0348$-$5016 is favored over the Wide T6 fit; its H-band spectrum is considerably less noisy and its recomputed Q1 fit also favors T3, although the Deep J-band peak is flagged. T3 is therefore provisionally adopted for the consolidated source E034825, while its original Wide T6 fit and selection record are retained. For E0352$-$4910 the Deep T6 fit is more convincing than the noisy Wide L9 fit, although only 48 Deep samples are valid for fitting. For E0359$-$4740 the Deep T5 fit is shown, based on only 38 samples. The Wide T8 fit for E0403$-$4725 is tentative, and the source remains inconclusive in the DR1 sample. For E0404$-$4639 the Wide T3 fit better represents the T-dwarf morphology than the noisy Deep L8 fit. For E0418$-$4804 the Deep T6 spectrum is preferred over the Wide T3 fit. The smoother Q1 spectrum and the Deep fit both favor T6, consistent with the previously published subtype, but most of the Q1 J- and H-band peaks are flagged. The Deep H-band peak has 118 valid samples, compared with nine in Q1 over $1.50$--$1.67\,\mu$m. The provisional T6 subtype is therefore retained.

	The two newly highlighted candidates E0331$-$2725 and E0331$-$2712 (E033118 and E033127 in DR1) favor T9 when the Q1 spectra are fitted using the DR1 method, whereas their original DR1 fits favor T7. Both have improved valid coverage of the J- and H-band peaks in DR1. Although both Q1 spectra have 492 samples in the fitting interval, only 106 and 348, respectively, satisfy the validity criteria. Their flux fluctuations are large relative to the fitted-template peaks (Figure~\ref{fig:q1-dr1}). Their classification as promising late-T candidates is supported by the combined-grism assessment in Section~\ref{sec:blue-red}, but their provisional DR1 T7 subtypes are retained.

	Overall, no systematic improvement in spectral quality from Q1 to DR1 is apparent for these objects. Even within DR1, the Wide and Deep extractions of the same source can yield substantially different best-fitting templates. The usable coverage of the spectral features is more informative than the number of valid samples alone. The comparison includes spectra that did not satisfy the DR1 selection criteria and does not change the original selection or visual-interest flags.

	\begin{figure*}[t!]
		\centering
		\includegraphics[width=.8\textwidth]{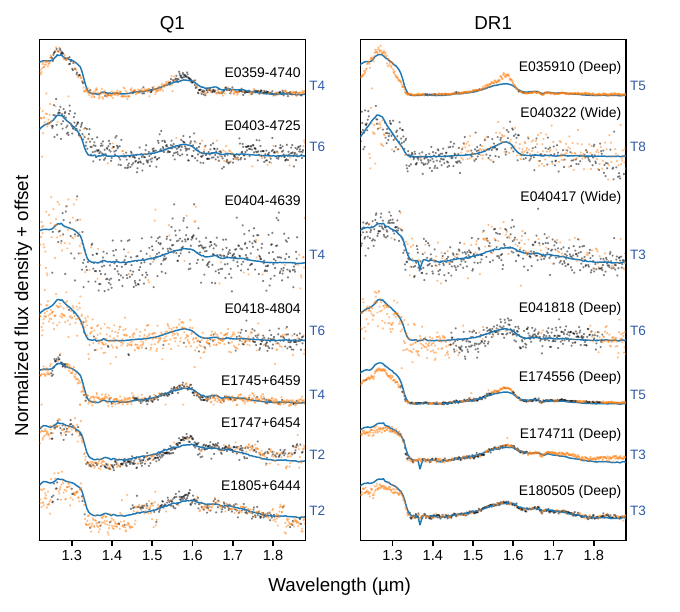}
		\atlascontinuedcaption{fig:q1-dr1}{Part 2 of 2 (the remaining seven Q1 candidates); display conventions are as in the first part.}
	\end{figure*}

	\subsection{Comparison with Published Catalogs}\label{sec:literature}

	To identify previously reported objects, the consolidated sample was compared with 14 published or compiled reference sets, including the DR1 searches of \citet{ZhengGu2026,DominguezTagle2026}, Q1 ultracool-dwarf studies \citep{Zerjal2026,Mohandasan2026,DominguezTagle2025}, and the companion search of \citet{Chen2026}. The comparison also included DES catalogs \citep{CarneroRosell2019,dalPonte2023}, the Pan-STARRS1 ultracool dwarf catalog \citep{Best2018}, the samples of \citet{Meisner2020a,Meisner2020b,Schneider2026}, the 20 pc census \citep{Kirkpatrick2024}, and the UltracoolSheet compilation (version 2.1.0; \citealt{Best2025UltracoolSheet}). Catalogs were obtained from the authors' tables, VizieR \citep{Ochsenbein2000}, or other published machine-readable resources. The original literature references are retained for individual objects.

	Literature counterparts were searched for within $5''$ of each Euclid source. An angular separation of $1''$ or less was taken as evidence of a provisional positional association, while larger separations required further investigation. Multiple neighbors within the same reference catalog were retained as ambiguous rather than assigned automatically. The 14 reference sets yield provisional positional associations for 176 unique Euclid sources. An additional 11 sources have potential counterparts at separations between $1.34''$ and $4.23''$ requiring further investigation. Provisional counterparts were identified for 99 and 118 Euclid sources in the DR1 searches of \citet{ZhengGu2026} and \citet{DominguezTagle2026}, respectively. The catalog counts overlap and must not be summed.

	The initial extract from the latter study contained 623 positions. Reexamination of the preprint yielded 624 distinct entries (614 from Table 3 and ten from Table 10), with the same 118 associated Euclid sources. The full catalog described in its Appendix A was not available, so the comparison remains incomplete relative to its reported 763 sources. The Q1 reference sets also retain their documented source-table coverage limitations. The complete photometric candidate catalogs of \citet{ZerjalDR12026} (Tables F.1--F.4) were not available for comparison at the time of this revision and were therefore not included in the literature cross-match.

	As additional checks, the 399 retained sources were compared with the 89 candidates of \citet{Honaker2026} (Table 4), the 22 Euclid objects of \citet{Martin2026} (Tables 4 and 10), and both components of the L/T-transition binary Euclid J1807+66AB \citep{MunozTorres2026}. All three comparisons used the published positions without proper-motion propagation and a search radius of $5\arcsec$. No positional counterparts were identified, leaving the original association counts unchanged.

	Combining the Q1 and external catalog comparisons gives 182 sources with provisional counterparts, 11 sources with potential counterparts requiring further investigation, and 206 without associations in the catalogs examined. Among the plausible candidates, the corresponding counts are 180, 11, and 128. All associations are provisional; positional proximity alone does not confirm the identification.

	In addition to the visual reassessment described in Section~\ref{sec:q1}, five adopted subtypes differ from the representative Euclid best fit after review of published classifications. Two objects have spectra whose fitted T3 and T5 subtypes are inconsistent with the morphology or affected by unreliable $J$-band measurements. For the motion-compatible literature counterparts WISEA J010116.12$-$520629.8 and WISEA J015507.35$-$421635.7, the published phototypes T8.5 and T9 are adopted, respectively \citep{Meisner2020b}, while the original Euclid results are retained.

	E030920 lies $0.38''$ from WISE J030919.67$-$501614.3 (WISEA J030919.70$-$501614.2 in \citet{Greco2019}); the original visual assessment favors a later subtype than the T5 best fit, and the published spectroscopic T7 subtype is adopted. For E032339, the flagged $J$- and $H$-band peaks render the T0 fit unreliable; the association at $0.13''$ with WISEPC J032337.53$-$602554.9 favors the published T8.5 subtype \citep{Kirkpatrick2011,Kirkpatrick2021}. For E041358, provisionally associated with WISE J041358.14$-$475039.3, the published spectroscopic T9 type \citep{Mace2013} agrees with the independent Deep T9 fit rather than the Wide T3 fit. T9 is therefore adopted for this source. The original fits are retained, and the revised adopted subtypes and identifications are treated as provisional. These decisions do not alter any of the original visual-interest flags.

	The comparison with the two DR1 studies was restricted to plausible candidates with unique provisional positional associations and published numerical T subtypes. Subtype qualifiers were ignored. The adopted subtypes agree to within one subtype for 73 of 99 candidates (74\%) in \citet{ZhengGu2026} and 94 of 117 (80\%) in \citet{DominguezTagle2026}. Exact agreement was found for 14 and 42 candidates, respectively. Six candidates differ by at least three subtypes from the classifications of \citet{ZhengGu2026} and 15 from those of \citet{DominguezTagle2026}.

	Before the final literature-informed revisions, all 15 T0 candidates in the present sample with positional associations in these two studies were classified as T3--T5 in at least one of them; after revising E032339, the same discrepancy applies to all 14 remaining associated T0 candidates. This supports the interpretation of the T0 excess as at least partly a template-fitting ambiguity. The two comparisons overlap, use Euclid observations, and do not provide independent spectroscopic confirmations; discrepant subtypes are not automatically replaced.

	For the 17 distinct candidates with discrepancies of at least three subtypes, the contributions to $\chi^2$ were examined for both the original red-grism fits and the templates corresponding to the published subtypes. Both adjacent integer standards were used for fractional subtypes. Four wavelength intervals were considered ($1.22$--$1.33$, $1.33$--$1.50$, $1.50$--$1.65$, and $1.65$--$1.88\,\mu$m), broadly representing the $J$- and $H$-band peaks and adjacent absorption troughs. The original valid samples and the independently fitted full-spectrum scale factors for each template were retained.

	For E030254, the T3 template better reproduces the combined peak regions, whereas T0 is favored by the global fit because of its better agreement in the troughs. For E031807 and E034018, the exclusion of flagged measurements leaves no valid samples in the central $J$-band peak ($1.24$--$1.30\,\mu$m), substantially reducing the spectral information available for subtype determination. E061918 exhibits the same peak-versus-trough preference as E030254. For both E030254 and E061918, this preference persists when each internal wavelength boundary is varied independently by $\pm0.02\,\mu$m. This pattern is not seen in all discrepant cases. These findings emphasize the importance of visual assessment and the provisional nature of the adopted subtypes.

	\subsection{Search for Motion-compatible Counterparts}\label{sec:motion}

	The positional comparison can miss counterparts whose coordinates refer to substantially earlier observation epochs. SIMBAD \citep{Wenger2000} and CatWISE2020 \citep{Eisenhardt2020,Marocco2021} were therefore queried within $120''$ and $60''$, respectively, for all 217 sources without a provisional positional association, together with the 16 already-associated promising late-T candidates. All 466 queries (233 sources in each database) returned valid, non-truncated responses. The SIMBAD and CatWISE query records and available astrometric uncertainties are retained.

	For each of the 233 sources, the dates of the earliest and latest exposures contributing to the relevant Euclid MER mosaics were retrieved from the ESA archive. These dates bound the observing interval but do not establish the epoch of an individual catalog position. For references with a coordinate epoch and proper-motion components, the minimum nominal angular separation between the reference trajectory and the Euclid position over the mosaic interval was examined. CatWISE stationary-fit positions and motion-fit positions at their reference epoch (MJD 57170) were treated separately. Annual parallax, astrometric covariances, and possible blending-induced shifts were not modeled, so these separations are screening diagnostics rather than astrometric confirmation.

	CatWISE neighbors were inspected if their stationary or minimum propagated separation was at most $5''$. Red sources with $W1-W2\ge1$ mag on the Vega system (including valid lower limits), $W2$ S/N $\ge5$, and a minimum propagated separation $\le2''$ were prioritized. For a more restrictive subset, a combined formal proper-motion significance of at least three was required. This significance was calculated by adding the signal-to-noise ratios of the two motion components in quadrature. Motion solutions with indicated artifacts or passive blend components were excluded from this subset. Neither a red CatWISE counterpart nor a SIMBAD entry without an identified brown-dwarf reference establishes prior discovery.

	For the previously unassociated promising late-T candidates, the motion review identified one additional published candidate (Section~\ref{sec:late}). Elsewhere in the sample, the Euclid T0 candidate associated provisionally with CWISE J134720.42+682042.7 has a minimum propagated separation of $1.17''$ and a previous T2 phototype in the low-probability companion table of \citet{Rothermich2024}. This does not establish physical association with the proposed primary, and the original provisional subtype is retained. Nominally compatible trajectories were also recovered for three sources whose initial positional counterparts required further investigation in the Meisner catalogs. More precise source-specific astrometry will be required to validate these associations.

	\section{Promising Late-T Candidates}\label{sec:late}

	Based on visual inspection of their spectra, 38 sources were identified as particularly promising late-T candidates, comprising 32 Wide and six Deep sources. Their provisional types range from T6 to T9, including two T6 objects near the earlier boundary of the late-T sequence. Two Deep candidates were added following the combined blue- and red-grism assessment in Section~\ref{sec:blue-red}. The sample is defined by the manual visual-interest flag, rather than a spectral-type cut alone. Table~\ref{tab:late} gives their coordinates, photometry, provisional classifications, distances, and association categories.

	Provisional positional counterparts were identified for 16 of these candidates in the initial catalog comparison. Among the other 22, E021622 is motion-compatible with CWISE J021621.35$-$494226.3, previously listed as a candidate with a phototype of approximately T8 and an estimated distance of 34.9 pc in Table 2 of \citet{Kirkpatrick2024}. Its stationary separation from Euclid is $5.28''$, but its nominal trajectory approaches within $0.92''$ over the relevant mosaic interval. SIMBAD links the identifier to that paper. This object is therefore treated as a previously reported candidate association, although its identification is not confirmed.

	Among the remaining 21 sources, nine have red motion-compatible CatWISE counterparts, two of which meet the stronger motion-quality criterion. Two additional sources have close stationary CatWISE neighbors whose motion trajectories are inconsistent with the Euclid positions; four have wider neighbors requiring inspection. For six, no nearby or motion-compatible counterpart was found under the screening criteria. No previous brown-dwarf report was identified for these 21 sources in the searched references. Given the incomplete catalog coverage, uncertain epochs and possible astrometric errors, these 21 sources are not claimed as confirmed new discoveries.

	The 59 displayed entries (including two reported recoveries) in an independently posted, non-refereed online candidate list on Skydex \citep[posted 2026 December 13, commit 730c0e3]{skydex:euclid-dr1-faint-t-dwarf-candidates} were also screened. Six retained sources have close positional counterparts, including five without an initial candidate association, but none belongs to the 38 promising late-T candidates. This separate evidence is retained in the supplementary cross-match audit; the online phototypes are not treated as confirmed classifications, and the paper-based association counts are unchanged.

	\begin{figure*}[tp!]
		\centering
		\includegraphics[width=.8\textwidth]{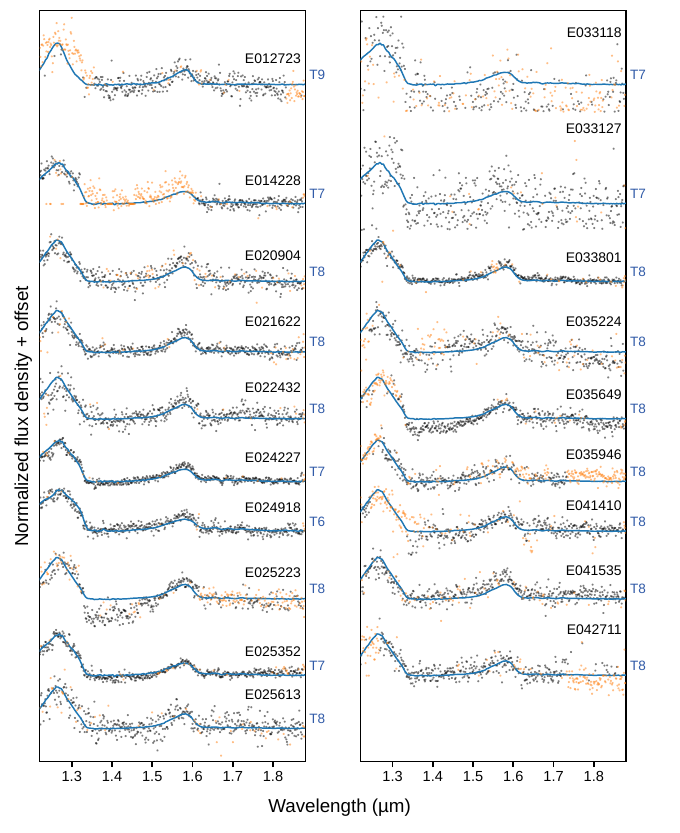}
		\caption{NISP red-grism spectra of the 38 promising late-T candidates, ordered by increasing right ascension, within each part from top to bottom in the left column and then the right column. Black and orange points denote valid and invalid Euclid spectral samples, respectively; blue curves show the best-fitting Burgasser templates. Each spectrum and its fitted template are normalized by the positive template peak over $1.22$--$1.88\,\mu$m and shifted by additive vertical offsets. Extreme observed values outside the displayed normalized range are omitted; no smoothing or interpolation of the observed data is performed. The labels identify the objects in Table~\ref{tab:late} and Figure~\ref{fig:images}. Subtypes are provisional. Part 1 of 2 (19 candidates).}
		\label{fig:late}
	\end{figure*}

	\begin{figure*}[t!]
		\centering
		\includegraphics[width=.8\textwidth]{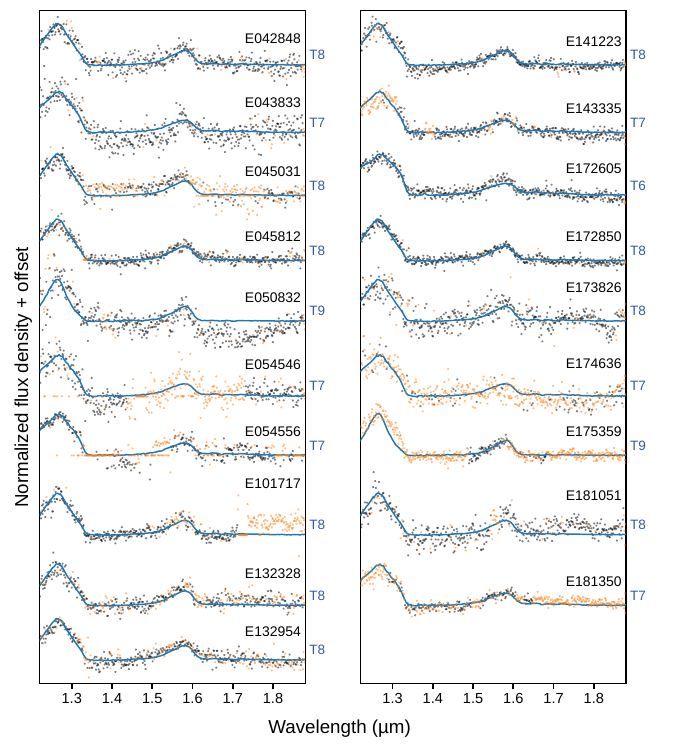}
		\atlascontinuedcaption{fig:late}{Part 2 of 2 (the remaining 19 candidates); display conventions are as in the first part.}
	\end{figure*}

	The spectra in Figure~\ref{fig:late} illustrate the characteristic maxima near the $J$ and $H$ bands, their intervening absorption, and the variety of spectral quality in the selected sample. Several objects have noisy or flagged regions that affect one of the peaks. Their inclusion reflects the visual evidence for a late-T morphology in the remaining data, not confidence in the exact subtype.

	\begin{figure*}[p]
		\centering
		\includegraphics[width=\textwidth,height=.83\textheight,keepaspectratio]{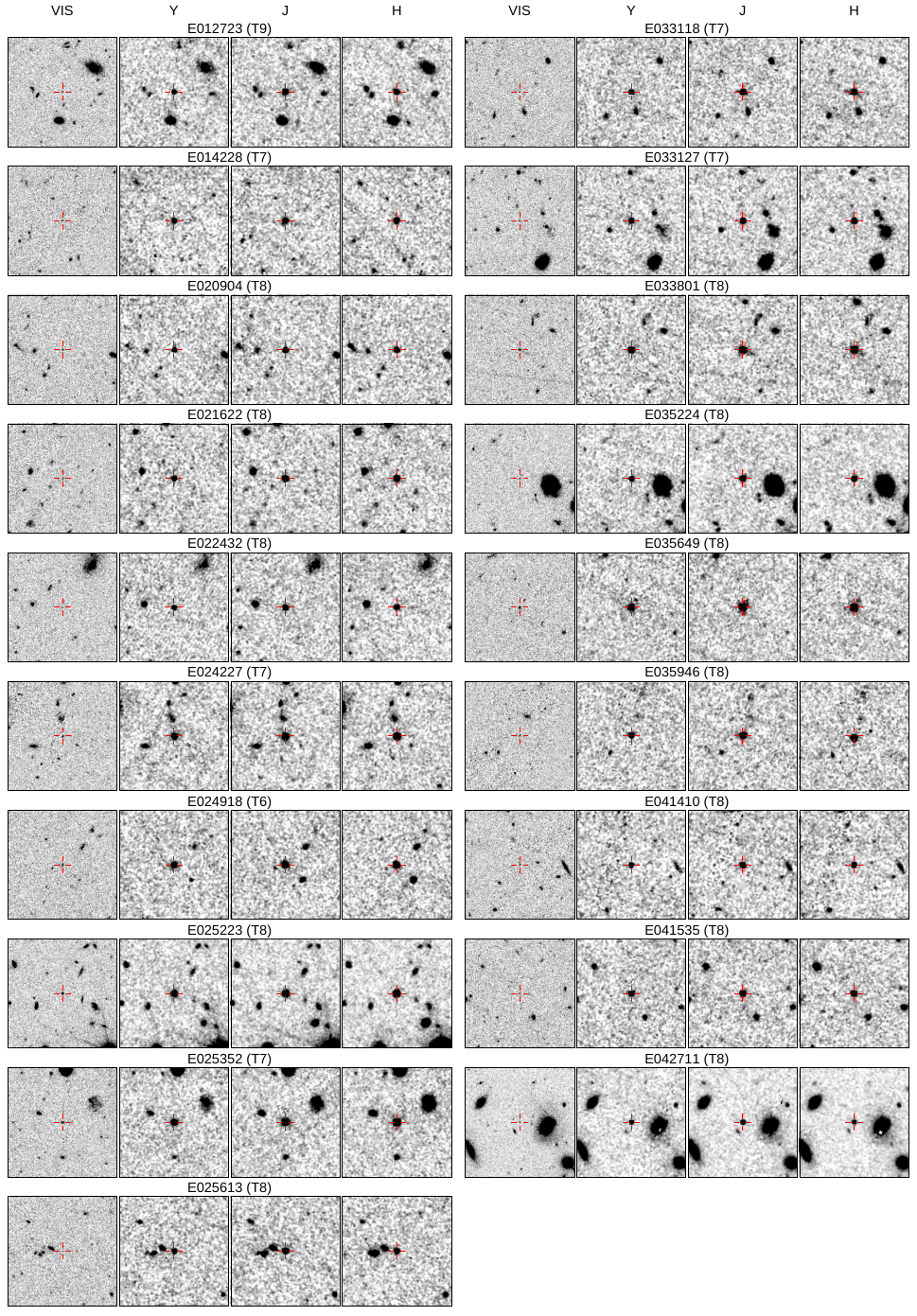}
		\caption{Euclid MER cutouts of the first 19 promising late-T candidates in increasing right ascension, following the order of Figure~\ref{fig:late}. Each object is shown in VIS, $\ye$, $\je$, and $\he$ (left to right) using $20''$ cutout requests. Red crosshairs indicate the cataloged positions. The images retain the individually scaled grayscale displays used during visual inspection and cannot be compared quantitatively in brightness. North is up and east is to the left.}
		\label{fig:images}
	\end{figure*}

	\begin{figure*}[p]
		\centering
		\includegraphics[width=\textwidth,height=.83\textheight,keepaspectratio]{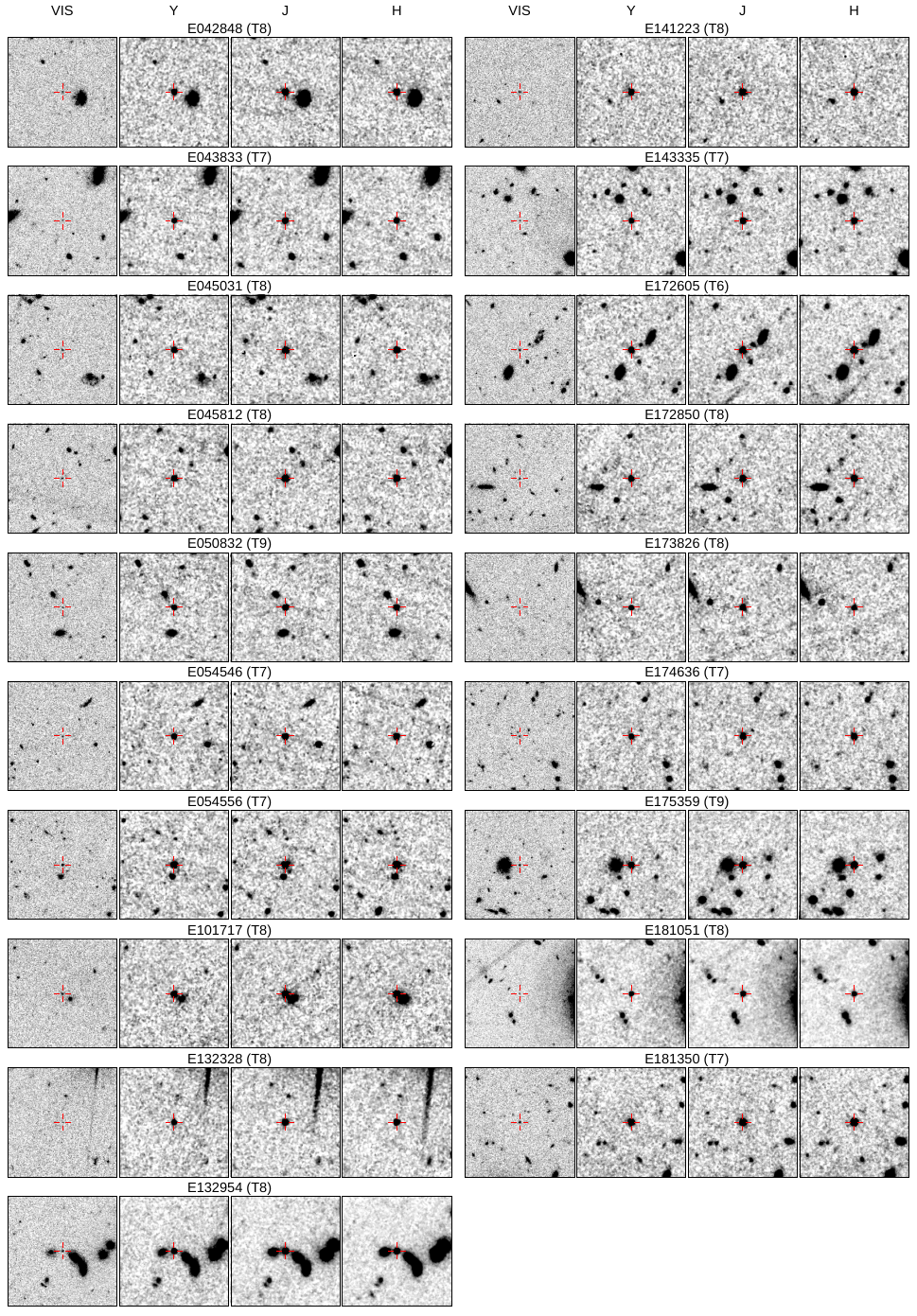}
		\atlascontinuedcaption{fig:images}{Euclid MER cutouts of the remaining 19 promising late-T candidates in increasing right ascension. Display conventions are as in the first part.}
	\end{figure*}

	\begin{deluxetable*}{lcrrcccccl}
\tabletypesize{\footnotesize}
\tablecaption{Properties of the 38 Promising Late-T Candidates\label{tab:late}}
\tablehead{\colhead{Object} & \colhead{Survey} & \colhead{R.A. (deg)} & \colhead{Decl. (deg)} & \colhead{$\ye$ (mag)} & \colhead{$\je$ (mag)} & \colhead{$\he$ (mag)} & \colhead{SpT} & \colhead{$d_J$ (pc)} & \colhead{Assoc.}}
\startdata
E012723 & W & 21.846224 & -56.357762 & $22.74\pm0.04$ & $21.92\pm0.02$ & $22.50\pm0.03$ & T9 & $25.3^{+5.8}_{-4.7}$ & N \\
E014228 & W & 25.616015 & -55.737963 & $21.86\pm0.03$ & $21.31\pm0.03$ & $21.42\pm0.02$ & T7 & $69.0^{+15.9}_{-12.9}$ & N \\
E020904 & W & 32.268144 & -52.651541 & $22.52\pm0.04$ & $21.98\pm0.02$ & $22.51\pm0.04$ & T8 & $56.1^{+12.9}_{-10.5}$ & N \\
E021622 & W & 34.091193 & -49.706960 & $21.83\pm0.03$ & $21.46\pm0.02$ & $21.83\pm0.03$ & T8 & $44.0^{+10.1}_{-8.2}$ & P \\
E022432 & W & 36.132833 & -35.852424 & $22.29\pm0.04$ & $21.83\pm0.03$ & $22.48\pm0.04$ & T8 & $52.4^{+12.1}_{-9.8}$ & N \\
E024227 & W & 40.611596 & -37.188700 & $21.27\pm0.02$ & $20.75\pm0.01$ & $21.13\pm0.02$ & T7 & $53.1^{+12.2}_{-9.9}$ & L \\
E024918 & W & 42.325756 & -63.015879 & $21.68\pm0.03$ & $21.22\pm0.02$ & $21.81\pm0.03$ & T6 & $91.5^{+21.1}_{-17.1}$ & N \\
E025223 & W & 43.097659 & -55.184179 & $21.30\pm0.01$ & $21.02\pm0.01$ & $21.41\pm0.01$ & T8 & $35.9^{+8.3}_{-6.7}$ & N \\
E025352 & W & 43.468036 & -61.790075 & $21.26\pm0.02$ & $20.81\pm0.01$ & $21.16\pm0.01$ & T7 & $54.8^{+12.6}_{-10.3}$ & L \\
E025613 & W & 44.053387 & -38.040959 & $22.27\pm0.03$ & $21.73\pm0.03$ & $22.58\pm0.03$ & T8 & $50.0^{+11.5}_{-9.4}$ & N \\
E033118 & D & 52.826875 & -27.430370 & $22.54\pm0.03$ & $22.06\pm0.02$ & $22.39\pm0.03$ & T7 & $97.2^{+22.4}_{-18.2}$ & L \\
E033127 & D & 52.861095 & -27.211263 & $22.15\pm0.03$ & $21.90\pm0.02$ & $22.21\pm0.03$ & T7 & $90.4^{+20.8}_{-16.9}$ & L \\
E033801 & W & 54.504908 & -38.866672 & $21.30\pm0.02$ & $20.97\pm0.02$ & $21.17\pm0.02$ & T8 & $35.1^{+8.1}_{-6.6}$ & L \\
E035224 & W & 58.099090 & -32.467315 & $22.26\pm0.03$ & $21.77\pm0.02$ & $22.25\pm0.03$ & T8 & $50.8^{+11.7}_{-9.5}$ & N \\
E035649 & W & 59.204983 & -29.310569 & $21.00\pm0.01$ & $20.65\pm0.01$ & $21.00\pm0.01$ & T8 & $30.3^{+7.0}_{-5.7}$ & L \\
E035946 & W & 59.941592 & -30.790025 & $21.58\pm0.03$ & $21.02\pm0.02$ & $21.36\pm0.02$ & T8 & $35.9^{+8.3}_{-6.7}$ & N \\
E041410 & W & 63.541180 & -35.889988 & $22.30\pm0.04$ & $21.72\pm0.03$ & $22.57\pm0.04$ & T8 & $49.6^{+11.4}_{-9.3}$ & N \\
E041535 & W & 63.897277 & -42.120059 & $21.94\pm0.03$ & $21.73\pm0.02$ & $22.19\pm0.03$ & T8 & $50.0^{+11.5}_{-9.4}$ & L \\
E042711 & W & 66.793897 & -43.084577 & $22.32\pm0.04$ & $21.77\pm0.03$ & $22.27\pm0.03$ & T8 & $50.7^{+11.7}_{-9.5}$ & N \\
E042848 & W & 67.201593 & -26.127257 & $21.95\pm0.03$ & $21.36\pm0.02$ & $21.93\pm0.02$ & T8 & $42.1^{+9.7}_{-7.9}$ & L \\
E043833 & W & 69.637334 & -23.120755 & $22.32\pm0.03$ & $21.77\pm0.02$ & $22.22\pm0.03$ & T7 & $85.0^{+19.6}_{-15.9}$ & N \\
E045031 & W & 72.627114 & -27.831425 & $21.35\pm0.03$ & $20.90\pm0.02$ & $21.50\pm0.03$ & T8 & $34.0^{+7.8}_{-6.4}$ & N \\
E045812 & W & 74.549513 & -33.974155 & $21.44\pm0.02$ & $20.99\pm0.01$ & $21.72\pm0.02$ & T8 & $35.5^{+8.2}_{-6.6}$ & L \\
E050832 & W & 77.135191 & -46.679819 & $22.68\pm0.03$ & $22.11\pm0.02$ & $22.73\pm0.03$ & T9 & $27.5^{+6.3}_{-5.2}$ & N \\
E054546 & W & 86.442726 & -58.790355 & $21.50\pm0.02$ & $21.14\pm0.02$ & $21.77\pm0.02$ & T7 & $63.7^{+14.7}_{-11.9}$ & N \\
E054556 & W & 86.483256 & -61.401288 & $21.08\pm0.02$ & $20.79\pm0.02$ & $21.06\pm0.02$ & T7 & $54.2^{+12.5}_{-10.1}$ & N \\
E101717 & W & 154.319706 & 72.915923 & $21.26\pm0.02$ & $20.82\pm0.02$ & $21.28\pm0.02$ & T8 & $32.8^{+7.6}_{-6.1}$ & N \\
E132328 & W & 200.868077 & 68.394522 & $21.81\pm0.02$ & $21.35\pm0.02$ & $21.85\pm0.02$ & T8 & $41.9^{+9.7}_{-7.9}$ & N \\
E132954 & W & 202.476289 & 68.289830 & $21.19\pm0.02$ & $20.72\pm0.01$ & $21.32\pm0.02$ & T8 & $31.3^{+7.2}_{-5.9}$ & L \\
E141223 & W & 213.096117 & 68.323548 & $21.45\pm0.02$ & $21.08\pm0.02$ & $21.58\pm0.03$ & T8 & $37.0^{+8.5}_{-6.9}$ & L \\
E143335 & W & 218.397247 & 69.136692 & $22.28\pm0.03$ & $21.78\pm0.02$ & $22.26\pm0.02$ & T7 & $85.4^{+19.7}_{-16.0}$ & L \\
E172605 & W & 261.522089 & 58.845904 & $21.57\pm0.02$ & $21.16\pm0.01$ & $21.35\pm0.02$ & T6 & $89.3^{+20.6}_{-16.7}$ & L \\
E172850 & D & 262.206410 & 65.789346 & $21.65\pm0.03$ & $21.13\pm0.02$ & $21.65\pm0.02$ & T8 & $37.8^{+8.7}_{-7.1}$ & L \\
E173826 & W & 264.606914 & 56.603332 & $22.63\pm0.04$ & $22.08\pm0.03$ & $22.94\pm0.04$ & T8 & $58.7^{+13.6}_{-11.0}$ & N \\
E174636 & D & 266.651664 & 65.338876 & $23.31\pm0.02$ & $22.85\pm0.02$ & $23.43\pm0.02$ & T7 & $139.8^{+32.2}_{-26.2}$ & N \\
E175359 & D & 268.496114 & 68.404576 & $22.25\pm0.01$ & $21.79\pm0.01$ & $22.31\pm0.01$ & T9 & $23.8^{+5.5}_{-4.5}$ & L \\
E181051 & W & 272.711880 & 72.393814 & $22.13\pm0.02$ & $21.67\pm0.02$ & $22.09\pm0.03$ & T8 & $48.6^{+11.2}_{-9.1}$ & N \\
E181350 & D & 273.457790 & 65.524750 & $22.25\pm0.01$ & $21.88\pm0.01$ & $22.14\pm0.01$ & T7 & $89.4^{+20.6}_{-16.7}$ & L \\
\enddata
\tablecomments{Object labels correspond to Figures~\ref{fig:late} and \ref{fig:images}; W and D denote Wide and Deep. Magnitudes are AB with formal T-PHOT uncertainties. The complete catalog retains full precision and exact signed Euclid identifiers. SpT is provisional adopted subtype; $d_J$ is the nominal $\je$-band photometric distance in pc with asymmetric bounds at fixed subtype. The bounds include the calibration scatter and formal photometric error but not additional uncertainty due to subtype misclassification, possible contamination, or unresolved multiplicity. L: initial positional association with a published Q1 or literature candidate (16); P: additional previously published motion-compatible candidate (1); N: no previous brown-dwarf report identified (21). These categories are provisional and N does not imply absence of an ordinary catalog counterpart.}
\end{deluxetable*}

	The VIS and NISP cutouts of all 38 candidates (Figure~\ref{fig:images}) were examined for possible contamination of the photometry or slitless spectra. Most candidates appear compact in the NIR and faint or absent in VIS. A relatively prominent source lies near E024227, and two objects lie just to the left of E025613. E033118 has a resolved neighbor located a few arcseconds away, and E033127 has several nearby resolved sources, including bright extended objects. A relatively prominent neighbor is also visible near E035224. Bright extended sources surround E042711.

	The prominent neighbor of E042848 may affect the measurements. A relatively prominent source lies near E050832, and a close secondary object is visible immediately below E054556. E101717 has an apparently asymmetric or blended NIR profile, particularly in $\he$. A linear imaging feature appears close to E132328. E132954 lies between two prominent neighbors, including a bright extended source close to the right of the candidate. E143335 lies in a crowded field with several relatively bright neighboring sources. E172605 is surrounded by bright extended sources, and the brighter neighbor immediately to the left of E175359 may affect the measurements. A diffuse bright feature is visible near the edge of the E181051 cutout. The images are independently scaled, precluding quantitative brightness comparisons. Although nearby sources or apparent blending alone do not establish contamination, their possible influence on the photometry and slitless spectra cannot be excluded.

	For E054556 the corrected two-FWHM aperture magnitudes differ from the T-PHOT measurements by 0.63, 0.41, and 0.66 mag in $\ye$, $\je$, and $\he$, respectively. For E132954 the differences are 0.92, 0.92, and 0.80 mag. Their photometry and distances should therefore be treated with caution. E141223 appears relatively isolated despite differences of $-0.34$, $-0.36$, and $-0.24$ mag, illustrating that aperture discrepancies alone do not establish contamination. The image assessments were recorded without changing the visual-interest flags. The classifications and distances of all three candidates remain provisional.

	\section{Combined Blue- and Red-grism Spectroscopy}\label{sec:blue-red}

	Blue-grism diagnostics and Euclid-based templates were explored by \citet{DominguezTagle2026}. Here the extended wavelength coverage was tested with the original Burgasser standards. An exact match by object identifier across all 402 retained observations yielded blue-grism spectra for 16 Deep sources, of which 14 are plausible and two inconclusive. This small subset is unrepresentative of DR1. Both grisms were fitted separately and jointly over their full available ranges. The full-range red-grism fits are distinct from the original $1.22$--$1.88\,\mu$m fits.

	Only unflagged samples with finite flux, finite positive uncertainty, and at least one contributing dither were fitted. Templates were evaluated on the native grids without extrapolation. Both measurements in the overlap region were retained with a single positive scale factor per template in the joint fit. Correlated errors, calibration systematics, and template mismatch are unmodeled in $\chi^2_\nu$.

\begin{figure*}[tp!]
		\centering
		\includegraphics[width=.8\textwidth]{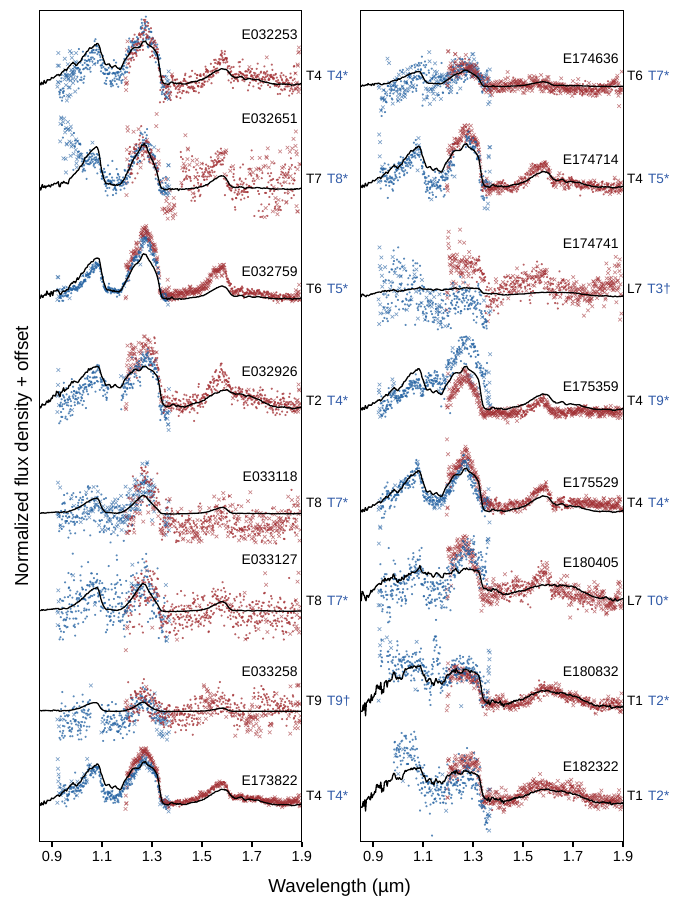}
		\caption{Combined NISP blue- and red-grism spectra for the 16 Deep objects with both grisms, ordered by increasing right ascension. Blue and red dots indicate valid samples in the respective grisms; crosses of the same colors denote invalid samples. Black curves show the joint best-fitting Burgasser templates. The spectra and templates share a positive display normalization, adjusted where necessary to retain noisy samples, and additive vertical offsets. Extreme off-scale samples are omitted. Black subtype labels indicate the joint best-fitting Burgasser templates. Blue labels indicate the provisional adopted DR1 subtypes ($*$), or the original red-grism best fits ($\dagger$) for inconclusive objects without an adopted subtype. The combined spectra of E175529 and E180405 exhibit similar morphology, although the latter is noisier, suggesting a later T subtype for E180405 than its joint and original red-grism fits indicate.}
		\label{fig:blue-red}
	\end{figure*}

	All 16 original red-grism subtypes and sample counts were reproduced over the restricted interval. The joint fits favor different templates for 12 objects (Figure~\ref{fig:blue-red}). Invalid samples are shown for visual assessment only.

	For E033118 and E033127, previously considered inconclusive, the blue-grism, full-range red-grism, and joint fits favor T9/T9/T8 and T8/T8/T8, respectively. Both fits are visually acceptable despite the noise. The provisional Q1 counterparts E0331$-$2725 and E0331$-$2712 were classified as T4 and T5, respectively \citep{Kiwy2026}. Both DR1 candidates were included in the promising late-T sample. The original restricted-range T7 fits were retained as their provisional subtypes despite the joint T8 results. E033258 favors T9 in all three fits, but its noisy spectrum remains inconclusive.

	For E174636, the joint T6 fit differs by one subtype from the original T7 fit. The two best joint fits differ by only $\Delta\chi^2=2.17$. For E174741 the blue-grism, full-range red-grism, and joint fits favor T9, T3, and L7, respectively. The overlapping wavelength samples do not establish a reliable common $J$-band peak. Its spectrum remains inconclusive.

	For E175359, the blue and joint fits favor T4 and the full-range red fit favors T9. The joint fit is visually poor ($\chi^2_\nu=14.61$); the valid wavelength ranges do not overlap and a bright nearby source warrants caution. The blue, full-range red, and joint fits for E180405 are T4/T0/L7, with poor joint agreement. For E182322 (T3/T2/T1), elevated flux near $1\,\mu$m may affect the joint classification. Its close neighbors deserve further investigation. The joint fits were used for visual assessment only. The adopted subtypes and corresponding distances were retained.

	\section{Photometric Distances}\label{sec:distances}

	The field-age Euclid absolute magnitude--spectral type relations published by \citet{Sanghi+2024} were used to estimate photometric distances. For a given adopted subtype and band, the distance is calculated as
	\begin{equation}
		d_{\rm phot}=10^{(m-M+5)/5}~\mathrm{pc}.
	\end{equation}
	Both apparent and absolute magnitudes are on the AB system; no Vega conversion or inter-filter transformation is applied. These estimates assume that the objects follow the field-dwarf calibration. Unresolved multiplicity, age, metallicity, and extinction are not accounted for on an object-by-object basis.

	The Q1 study reported mean and median distances derived from all three NISP bands and used their dispersion as an estimate of uncertainty. Here the $\je$-band T-PHOT distance is adopted as the primary estimate, with the $\ye$ and $\he$ distances retained as diagnostic measurements. The choice avoids treating the three subtype-dependent estimates as independent measurements and permits assessment of their consistency. It does not imply that $\je$ photometry is always unaffected by contamination.

	At fixed subtype, the formal photometric uncertainty was combined in quadrature with the intrinsic rms scatter of the absolute magnitude relation ($0.47$, $0.45$, and $0.44$ mag in $\ye$, $\je$, and $\he$, respectively). The resulting magnitude bounds were converted to distance bounds using the distance modulus.

	To assess sensitivity to the provisional classification, the adopted subtype was varied by one subtype in either direction. The interval was widened to two subtypes for sources in the manually selected high-S/N flagged subset, for explicitly ambiguous classifications, and for E034825, whose preferred Deep spectrum has a flagged $J$-band peak. The one-subtype interval was retained for literature-informed classifications.

	The sensitivity envelope spans the smallest lower bound and largest upper bound over the allowed subtypes, including photometric uncertainty and calibration scatter at each subtype. The interval is limited to the calibrated M6--T9 range, so the effect of a possible Y-dwarf classification cannot be assessed, particularly for T9 candidates. The envelope is not a statistical confidence interval.

	The MER aperture photometry (A-PHOT; \citealt{Merlin2019}) was additionally retrieved for the 319 plausible candidates. Corrected apertures with sizes corresponding to two and three times the measured FWHM were evaluated using the detection-image Kron flux multiplied by the ratio of band to detection-image aperture flux \citep{EuclidDR1MERPhotometryDPDD+2026}. The T-PHOT distances were retained as primary, and the aperture measurements were used as consistency checks. Among the 316 distance-eligible objects, 24 have a ratio between their largest and smallest nominal NISP distance greater than 1.5, and 50 differ by more than 0.3 mag between the corrected two-FWHM $\je$ aperture and the T-PHOT measurement. Of these 50 aperture discrepancies, 46 involve a signal-to-noise ratio below 10 in at least one of the three flux measurements used in the aperture correction. These diagnostics may reflect photometric quality, source structure, or inadequacy of the assumed subtype; they do not establish contamination.

	\subsection{Distance Results and Nearby Candidates}

	Three plausible sources are excluded from the distance analysis because focused visual reassessment indicates that their provisional types are particularly unreliable. For E041332, provisionally associated with CWISE J041332.41$-$642854.6, the Euclid spectrum's $H$-band resembles a T8 standard, but its flagged $J$-band flux is suppressed. \citet{Schneider2026} report a T6 phototype and a $W2$-based distance of 38 pc for that candidate. E052356 has an unusable $J$ band and a tentative T9 fit to the $H$ band. E182634 exhibits a peculiar spectrum and has two faint nearby objects, so possible contamination or unresolved multiplicity requires investigation. All three remain plausible T-dwarf candidates, but primary distance estimates are withheld. The corresponding conditional estimates and the independent literature value are retained in the audit records, not in the distance statistics.

	\begin{figure}[ht!]
		\centering
		\includegraphics[width=\columnwidth]{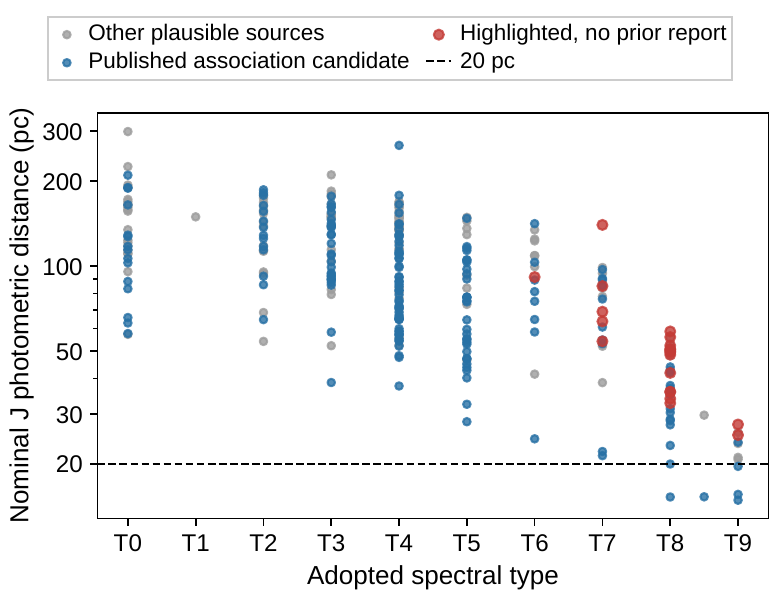}
		\caption{Nominal $\je$-band photometric distances as a function of provisional adopted subtype. Highlighted candidates without an identified previous brown-dwarf report, sources with published association candidates, and the remaining plausible sources are shown separately as red, blue and light-gray dots, respectively. The 20 pc reference line is illustrative. Three sources with particularly unreliable subtypes are excluded.}
		\label{fig:distance}
	\end{figure}

	\begin{figure}[ht!]
		\centering
		\includegraphics[width=\columnwidth]{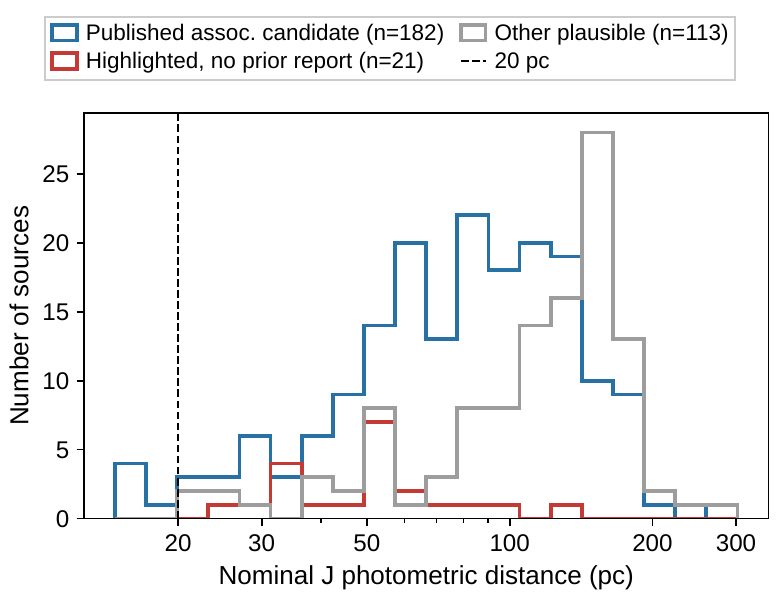}
		\caption{Distribution of nominal $\je$-band distances for the 316 distance-eligible plausible candidates, in the same categories as Figure~\ref{fig:distance}. Distances depend on provisional subtypes and the empirical field-age calibration. No completeness or volume correction has been applied.}
		\label{fig:distancehist}
	\end{figure}

	The remaining 316 plausible sources have nominal distances from 14.9 to 299 pc (median 92.0 pc; Figures~\ref{fig:distance} and \ref{fig:distancehist}). Six have nominal distances below 20 pc, all with previous provisional literature associations. For an additional 42 objects, the subtype-sensitivity ranges extend below 20 pc despite nominal distances outside that volume. Membership in the 20 pc volume therefore remains uncertain for these 42 candidates.

	The 38 promising late-T candidates have nominal distances of 23.8--139.8 pc (median 50.0 pc), and the 21 without an identified previous brown-dwarf report have distances of 25.3--139.8 pc (median 50.7 pc). None of the 38 has a nominal distance within 20 pc. However, the sensitivity envelopes extend into this volume for 21 candidates, including 11 of the 21 without an identified previous report. Independent subtype and parallax determinations are essential before drawing conclusions about their distances.

	\subsection{Comparison with Published Trigonometric Parallaxes}\label{sec:parallax}

	Six distance-eligible plausible sources were identified with provisional positional associations to UltraCoolSheet entries having published parallaxes \citep{Best2025UltracoolSheet,Kirkpatrick2021}. Their separations are $0.13''$--$0.44''$ from the published compilation positions. Table~\ref{tab:parallaxes} compares the homogeneous $J$-band estimates with reciprocal-parallax distances. A seventh potential counterpart at $1.38''$ (E044854) remains inspection-only and is excluded. Photometric distances are retained as the primary estimates; the parallaxes are external checks, conditional on the identifications.

	\begin{deluxetable}{lccccc}
\tablecaption{Comparison with published parallaxes\label{tab:parallaxes}}
\tablehead{\colhead{Euclid} & \colhead{Adopted} & \colhead{Lit.} & \colhead{$d_J$} & \colhead{$\varpi$} & \colhead{$d_\varpi$} \\
\colhead{Name} & \colhead{type} & \colhead{type} & \colhead{(pc)} & \colhead{(mas)} & \colhead{(pc)}}
\startdata
E024125 & T6 & T7 & $24.5^{+5.6}_{-4.6}$ & $53.1\pm2.5$ & $18.8^{+0.9}_{-0.8}$ \\
E030920 & T7 & T7 & $22.1^{+5.1}_{-4.1}$ & $62.2\pm2.8$ & $16.1^{+0.8}_{-0.7}$ \\
E032339 & T8.5 & T8.5 & $15.3^{+3.5}_{-2.9}$ & $71.7\pm2.3$ & $13.9^{+0.5}_{-0.4}$ \\
E041358 & T9 & T9 & $19.6^{+4.5}_{-3.7}$ & $50.7\pm3.3$ & $19.7^{+1.4}_{-1.2}$ \\
E051209 & T9 & T8.5 & $15.6^{+3.6}_{-2.9}$ & $47.0\pm2.5$ & $21.3^{+1.2}_{-1.1}$ \\
E113832 & T8 & T7.5 & $15.3^{+3.5}_{-2.9}$ & $40.7\pm7.1$ & $24.6^{+5.2}_{-3.6}$ \\
\enddata
\tablecomments{Provisional positional associations only. Parallaxes are from \citet{Kirkpatrick2021}; literature types are from the UltraCoolSheet \citep{Best2025UltracoolSheet}. $d_J$ uses the adopted subtype and its fixed-subtype magnitude-scatter bounds. $d_\varpi$ is the distance obtained by direct inversion of the published parallax. The lower and upper bounds were calculated by inverting $\varpi+\sigma_\varpi$ and $\varpi-\sigma_\varpi$, respectively. E113832 has a literature phototype.}
\end{deluxetable}

	The revised adopted subtypes for E030920 and E032339 change their nominal distances from 37.1 to 22.1 pc and from 74.5 to 15.3 pc, respectively, compared with parallactic distances of approximately 16.1 and 13.9 pc. E032339 illustrates how strongly an unreliable subtype can affect a photometric distance. Other objects show discrepancies in either direction, including E113832, whose published parallax has comparatively low significance. The small comparison sample is not representative of the full candidate catalog. It demonstrates the value of independent spectroscopic and astrometric follow-up, rather than a calibration of the photometric-distance relation.

	\section{Discussion}\label{sec:discussion}

	\subsection{Continuity with Q1 and Limitations of the Search}

	The present investigation retains the basic methodology of \citet{Kiwy2026}: a NIR color-based selection informed by synthetic photometry, followed by empirical template fitting and visual inspection of NISP spectra. It also retains the original fitting wavelength interval and the use of Euclid-specific absolute magnitude relations. The use of the refined Q1 criteria as a starting point reduces the work required to screen a substantially larger data set. The removal of a fixed FWHM cut, a modest broadening of the compactness interval, the Gaia exclusion, and the use of different Wide and Deep $H$-band limits modify the selection function. The number of candidates per square degree therefore cannot be directly compared with that of the earlier study, nor can the ratio be interpreted as a change in the space density of T dwarfs. The NISP-only color selection adopted here complements the optical--NIR photometric approach of \citet{ZerjalDR12026}, particularly for optically faint mid-to-late T dwarfs, while spectroscopic screening helps mitigate contamination from sources with similar NIR colors.

	The more conservative masking strategy reduces the influence of flagged data on the formal fit, but it can remove precisely those spectral regions that are needed to distinguish different subtypes. Conversely, retaining such data in a fit could introduce spurious features. The clean and flagged subsets presented in Appendix~\ref{app:atlases} illustrate why the spectral morphology and the distribution of flags must be assessed in addition to the fitting statistic. The permissive reduced-$\chi^2$ threshold is useful for retaining candidates for review, not for estimating the reliability of a fit. The large number of rejected spectra and the early-T excess in the adopted-type distribution underscore these limitations.

	The sample is not intended as a complete census. The color and S/N boundaries, the Gaia exclusion, the morphological restrictions, the availability of NISP spectra, and the use of a single empirical template library all contribute to incompleteness. Slitless spectral contamination, faint neighboring sources, atypical atmospheric properties, and low S/N can also lead to false positives among the retained plausible candidates. The selection function has not been calibrated through injection--recovery experiments or independently classified spectra. The 80 inconclusive sources are retained for future assessment but are not used in the plausible-sample statistics or distance analysis.

	\subsection{Priorities for Follow-up}

	The 38 promising late-T objects form a useful starting sample for targeted observations. Red, motion-compatible CatWISE counterparts provide independent photometry consistent with cool atmospheres and may help constrain proper motion. Candidates without suitable counterparts may also be of interest as particularly faint targets. Neither circumstance is sufficient to determine the reliability or novelty of an individual detection. A small search radius can miss counterparts observed at different epochs, while a wider search increases the chance of finding unrelated neighbors.

	Several priorities for subsequent work can be identified. Independent NIR spectroscopy covering the principal $J$ and $H$ features would improve the subtype determinations and help distinguish genuine T dwarfs from contaminants. Optical-to-mid-infrared photometry and high-resolution imaging could help identify unusually colored objects, nearby contaminants, and possible unresolved binaries. Finally, multi-epoch astrometry, including individually verified observation epochs and ultimately parallaxes, would permit reliable counterpart identifications and direct distances. The photometric distance sensitivity ranges can help prioritize targets, but they must not be used as evidence that these sources lie within a particular volume.

	\section{Conclusions}\label{sec:conclusions}

	The Q1 search for late-type brown dwarfs has been extended to the Euclid DR1-Foundation Wide and Deep surveys, retaining the original NIR color selection and adapting the refined photometric criteria to the new data set. The main findings are:
	\begin{enumerate}
		\item From 103,903 photometrically selected survey entries, automated template fitting and visual inspection identified 319 unique plausible T-dwarf candidates and 80 inconclusive sources after consolidation of the Wide and Deep samples.
		\item The provisional adopted types span T0--T9, including 87 candidates of type T6 or later. A subset of 38 particularly promising late-T candidates was selected, and their spectra and four-band images are presented, together with illustrative clean and flagged spectra and 16 combined blue- and red-grism spectra. The joint fits inform visual assessment but do not replace the original subtype classifications.
		\item Nine of the 15 published Q1 candidates are associated with retained DR1 sources. Uniform refitting of all 15 Q1 and 19 available DR1 red-grism spectra illustrates the sensitivity of the template subtypes to flagged spectral regions and differences between extractions. A literature and proper-motion investigation identifies 17 previously reported candidate associations among the 38 highlighted sources; for the remaining 21, no previous brown-dwarf report was identified in the searched references. These associations and possible discoveries require independent confirmation.
		\item Preliminary photometric distances are available for 316 plausible sources. Six have nominal distances below 20 pc, while the highlighted sample has a median distance of approximately 50 pc. Three plausible candidates with especially unreliable subtype classifications were excluded from the distance analysis.
	\end{enumerate}

	Euclid's deep NIR imaging and slitless spectroscopy enable searches for faint T-dwarf candidates over large areas. Spectral quality, subtype uncertainties, and astrometric epochs must be considered when interpreting the results. Independent spectroscopy and astrometry are especially valuable for the 21 promising late-T candidates without an identified previous brown-dwarf report.

	\begin{acknowledgments}
		This work has made use of the Euclid DR1 data from the \textit{Euclid} mission of the European Space Agency (ESA), 2026, \url{https://doi.org/10.57780/esa-d079c51}. The contributions of NASA, the Euclid Consortium, and the processing, calibration, and archive teams are gratefully acknowledged.

		CatWISE incorporates WISE and NEOWISE data. WISE is a joint project of the University of California, Los Angeles, and the Jet Propulsion Laboratory/California Institute of Technology; NEOWISE is a project of JPL/Caltech. Both were funded by NASA. This research has made use of the SIMBAD database and VizieR catalog access tool, operated at CDS, Strasbourg, France \citep{Wenger2000,Ochsenbein2000}, and NASA's Astrophysics Data System. Thanks are extended to the SPLAT developers \citep{Burgasser+2017} for the spectral standards, to \citet{Sanghi+2024} for the synthetic photometry and absolute magnitude relations, and to the catalog authors cited in Section~\ref{sec:literature} for their published data.

		The use of \texttt{Euclid\_tools} \citep{Kiwy2025} is acknowledged.

		Generative AI tools (OpenAI ChatGPT and Codex) assisted with the development, debugging, and review of analysis code, the preparation of figures and tables, and manuscript editing. Scientific calculations were performed using explicit numerical routines applied to Euclid archive measurements and published reference data, rather than using language-model predictions as measurements or classifications. Validation included row-by-row checks of the export-verifiable photometric selection criteria, checks of the spectral fitting routines and their handling of invalid samples, and the reproduction of all ten available historical DR1 fits in the Q1--DR1 comparison, with identical best-fitting subtypes and sample counts and reduced $\chi^2$ values agreeing within $10^{-6}$. The photometric distance calibration was checked against the published relations, and the estimates were assessed using cross-band and aperture-photometry diagnostics and comparison with published parallaxes where available. Published subtypes and astrometric association evidence were examined in the literature comparison. Publication tables and figures were checked for consistency with the catalog, source identifiers, spectral fit records, and sample membership.

		The author visually inspected all 3,803 template-selected spectra, reviewed the spectral and image atlases, and made the final decisions regarding candidate plausibility, adopted subtypes, and scientific interpretation. These validation procedures do not provide independent confirmation of the candidates or establish the completeness of the search. The author takes full responsibility for the scientific content and publication decisions.
	\end{acknowledgments}
	\facilities{Euclid (VIS, NISP)}
	\software{Astropy \citep{Astropy2022}, NumPy \citep{Harris2020}, SciPy \citep{Virtanen2020}, Matplotlib \citep{Hunter2007}, SPLAT \citep{Burgasser+2017}, \texttt{Euclid\_tools}}

	\section*{Data and Code Availability}
	The Euclid DR1-Foundation observational data used in this study are publicly accessible through the ESA Euclid Science Archive. The complete candidate catalog, the promising late-T candidate subset, and the literature association records are provided as machine-readable ancillary files accompanying this article. The \texttt{Euclid\_tools} software package is publicly available on \href{https://github.com/fkiwy/Euclid_tools}{GitHub} and archived on Zenodo \citep{Kiwy2025}. The study-specific analysis scripts are not publicly released.

	\clearpage
	\onecolumngrid
	\appendix

	\section{Additional Spectral Atlases}\label{app:atlases}

\begin{figure}[h!]
		\centering
		\includegraphics[width=.8\textwidth]{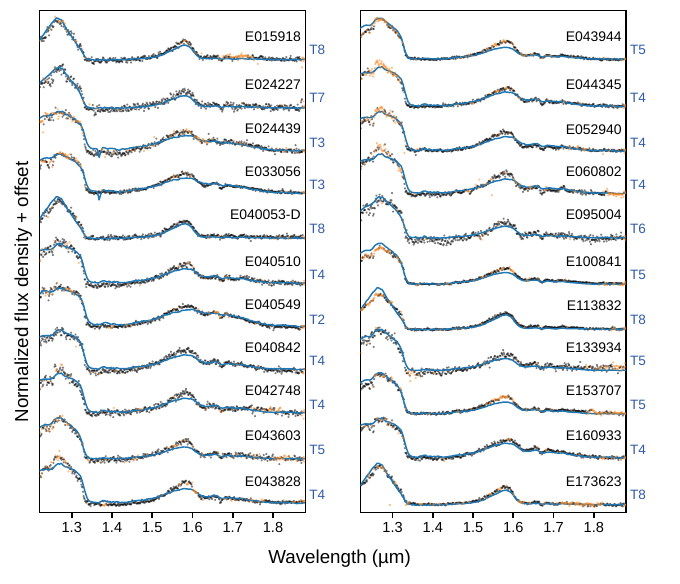}
		\caption{Spectra of the 22 visually selected relatively high-S/N clean candidates. The display conventions are as in Figure~\ref{fig:late}. The suffixes D and W distinguish the Deep and Wide spectra of E040053 in this figure and Figure~\ref{fig:flagged}, respectively.}
		\label{fig:clean}
	\end{figure}

\begin{figure}[h!]
		\centering
		\includegraphics[width=.8\textwidth]{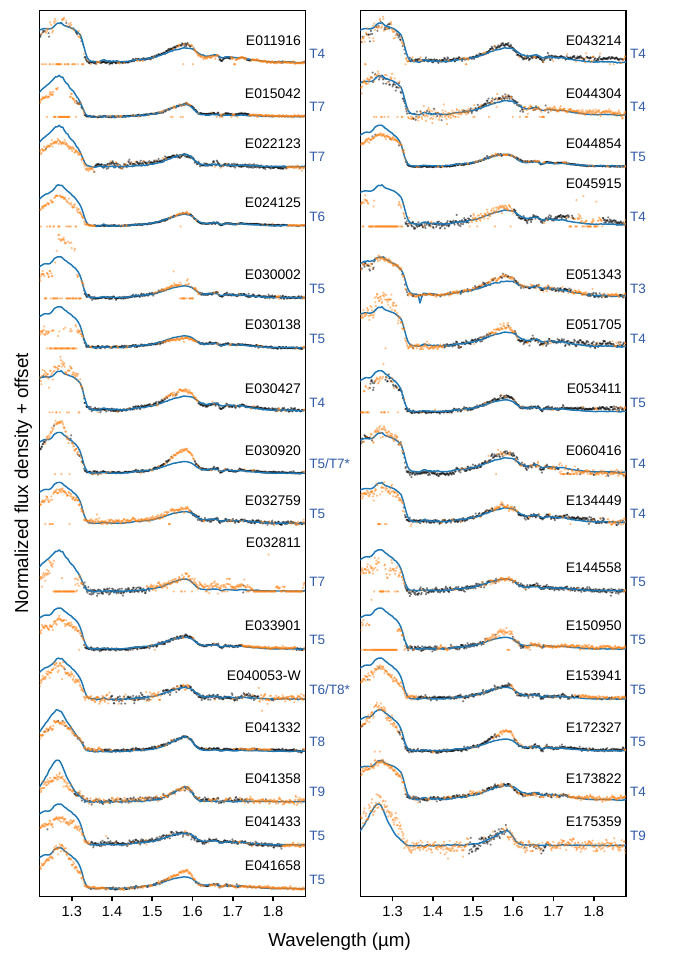}
		\caption{Spectra of the 31 visually selected relatively high-S/N candidates with flagged spectral regions. The display conventions are as in Figure~\ref{fig:late}. Flagged measurements are shown to contextualize the fits but were not used in the fitting statistic. For paired labels, the first subtype identifies the fitted template and the second ($*$) the provisional catalog subtype. E040053-W is the Wide observation of E040053-D in Figure~\ref{fig:clean}. For E041358 the Deep T9 spectrum is shown, while the representative Wide spectrum has a T3 best fit. The clean and flagged samples are not mutually exclusive at source level.}
		\label{fig:flagged}
	\end{figure}

	Figures~\ref{fig:clean} and~\ref{fig:flagged} illustrate spectra with substantial diagnostic information but different distributions of quality flags. They are selected examples of the plausible sample and are not intended to define an objective quality ranking.

	\clearpage

	\clearpage
	\onecolumngrid
	\begin{landscape}
		\pagestyle{empty}
		\makeatletter
		\let\LS@rot\catalog@rotate
		\makeatother
		\nolinenumbers

		\section{Complete Candidate Catalog}\label{app:catalog}
		Table~\ref{tab:all-candidates} lists all 399 retained unique sources (319 plausible and 80 inconclusive), in order of increasing right ascension. The literature references summarize provisional associations and potential counterparts; they do not establish identifications. The underlying source and evidence catalogs retain the full measurements, original fits, review notes, and individual cross-match records.
\begingroup
\footnotesize
\setlength{\tabcolsep}{1.8pt}
\renewcommand{\arraystretch}{1.12}
\par\medskip\refstepcounter{table}\label{tab:all-candidates}
\thispagestyle{empty}\noindent\textbf{Table~\thetable.} Properties of the 399 Retained Candidates\hfill\thepage\par\smallskip
\noindent\makebox[\linewidth][l]{\hspace*{-.75in}\begin{tabular}{llcrrcccccccll}
\hline\hline
Object & Euclid object ID & Survey & R.A. (deg) & Decl. (deg) & $\ye$ (mag) & $\je$ (mag) & $\he$ (mag) & SpT & $d_J$ (pc) & Inc. & Interest & Assoc. & Ref. \\
\hline
E000630-605843 & -16236503609786856 & W & 1.623650 & -60.978686 & $20.55\pm0.02$ & $20.18\pm0.01$ & $20.29\pm0.01$ & T3 & $79.4^{+18.3}_{-14.9}$ & 0 & --- & N & --- \\
E001008-623022 & -25347061625062086 & W & 2.534706 & -62.506209 & $22.26\pm0.04$ & $21.90\pm0.03$ & $22.49\pm0.04$ & T7$^{\dagger}$ & --- & 1 & --- & N & --- \\
E003505-652553 & -87695408654313054 & W & 8.769541 & -65.431305 & $20.85\pm0.02$ & $20.50\pm0.01$ & $20.79\pm0.02$ & T3 & $92.1^{+21.2}_{-17.2}$ & 0 & --- & P & \parbox[t]{.86in}{\raggedright 8} \\
E003658-540738 & -92425771541273084 & W & 9.242577 & -54.127308 & $21.70\pm0.03$ & $21.47\pm0.02$ & $21.66\pm0.03$ & T4 & $137.9^{+31.8}_{-25.8}$ & 0 & --- & N & --- \\
E003737-530635 & -94041356531097660 & W & 9.404136 & -53.109766 & $21.93\pm0.03$ & $21.53\pm0.02$ & $22.05\pm0.03$ & T1$^{\dagger}$ & --- & 1 & --- & N & --- \\
E005532-510133 & -138838378510257097 & W & 13.883838 & -51.025710 & $21.65\pm0.03$ & $21.20\pm0.02$ & $21.73\pm0.03$ & T0 & $134.5^{+31.0}_{-25.2}$ & 0 & --- & N & --- \\
E010040-562402 & -151669871564006669 & W & 15.166987 & -56.400667 & $20.88\pm0.01$ & $20.46\pm0.01$ & $20.91\pm0.01$ & T0 & $95.6^{+22.0}_{-17.9}$ & 0 & --- & N & --- \\
E010117-520627 & -153215029521073784 & W & 15.321503 & -52.107378 & $21.78\pm0.03$ & $21.36\pm0.02$ & $21.89\pm0.03$ & T8.5$^{*}$ & $29.7^{+6.8}_{-5.6}$ & 0 & --- & I & \parbox[t]{.86in}{\raggedright 3$^{\dagger}$, 7$^{\dagger}$} \\
E010538-532343 & -164073289533953364 & W & 16.407329 & -53.395336 & $22.17\pm0.04$ & $21.79\pm0.02$ & $22.30\pm0.03$ & T5 & $144.4^{+33.3}_{-27.1}$ & 0 & --- & N & --- \\
E011118-502248 & -178253262503800042 & W & 17.825326 & -50.380004 & $22.41\pm0.04$ & $21.89\pm0.03$ & $22.35\pm0.04$ & T6 & $124.5^{+28.7}_{-23.3}$ & 0 & --- & N & --- \\
E011250-530152 & -182086786530310144 & W & 18.208679 & -53.031014 & $21.44\pm0.02$ & $20.97\pm0.02$ & $21.25\pm0.02$ & T3 & $114.3^{+26.3}_{-21.4}$ & 0 & --- & N & --- \\
E011446-512248 & -186924359513798884 & W & 18.692436 & -51.379888 & $21.45\pm0.02$ & $21.17\pm0.01$ & $21.83\pm0.02$ & T9$^{\dagger}$ & --- & 1 & --- & N & --- \\
E011916-591121 & -198166084591891264 & W & 19.816608 & -59.189126 & $19.08\pm0.01$ & $18.66\pm0.01$ & $18.88\pm0.01$ & T4 & $37.7^{+8.7}_{-7.1}$ & 0 & F & P & \parbox[t]{.86in}{\raggedright 1$^{\dagger}$, 6$^{\dagger}$, 8, 9} \\
E012723-562128 & -218462237563577615 & W & 21.846224 & -56.357762 & $22.74\pm0.04$ & $21.92\pm0.02$ & $22.50\pm0.03$ & T9 & $25.3^{+5.8}_{-4.7}$ & 0 & L & N & --- \\
E013638-493558 & -241588823495995350 & W & 24.158882 & -49.599535 & $21.15\pm0.02$ & $20.76\pm0.01$ & $21.05\pm0.01$ & T3 & $104.0^{+24.0}_{-19.5}$ & 0 & --- & N & --- \\
E014228-554417 & -256160149557379628 & W & 25.616015 & -55.737963 & $21.86\pm0.03$ & $21.31\pm0.03$ & $21.42\pm0.02$ & T7 & $69.0^{+15.9}_{-12.9}$ & 0 & L & N & --- \\
E014852-551852 & -272178695553144544 & W & 27.217870 & -55.314454 & $21.96\pm0.03$ & $21.38\pm0.02$ & $22.01\pm0.02$ & T3 & $138.2^{+31.9}_{-25.9}$ & 0 & --- & N & --- \\
E015042-462156 & -276752881463656855 & W & 27.675288 & -46.365686 & $19.08\pm0.01$ & $18.77\pm0.01$ & $19.17\pm0.01$ & T7 & $21.4^{+4.9}_{-4.0}$ & 0 & F & P & \parbox[t]{.86in}{\raggedright 1$^{\dagger}$, 7, 8, 14, 15} \\
E015203-543622 & -280109991546060266 & W & 28.010999 & -54.606027 & $22.31\pm0.04$ & $21.99\pm0.02$ & $22.42\pm0.04$ & T7$^{\dagger}$ & --- & 1 & --- & N & --- \\
E015215-470423 & -280634490470731798 & W & 28.063449 & -47.073180 & $21.29\pm0.02$ & $20.78\pm0.01$ & $21.08\pm0.01$ & T4 & $100.0^{+23.0}_{-18.7}$ & 0 & --- & P & \parbox[t]{.86in}{\raggedright 8, 9} \\
E015406-553011 & -285229476555030415 & W & 28.522948 & -55.503042 & $20.29\pm0.01$ & $19.79\pm0.01$ & $20.27\pm0.01$ & T5 & $57.5^{+13.3}_{-10.8}$ & 0 & --- & P & \parbox[t]{.86in}{\raggedright 1$^{\dagger}$, 8} \\
E015508-421636 & -287831958422767297 & W & 28.783196 & -42.276730 & $22.19\pm0.03$ & $21.77\pm0.02$ & $22.26\pm0.03$ & T9$^{*}$ & $23.6^{+5.4}_{-4.4}$ & 0 & --- & I & \parbox[t]{.86in}{\raggedright 3$^{\dagger}$, 7$^{\dagger}$} \\
E015651-515513 & -292118304519203947 & W & 29.211830 & -51.920395 & $21.45\pm0.03$ & $21.11\pm0.02$ & $21.64\pm0.03$ & T0$^{\dagger}$ & --- & 1 & --- & N & --- \\
\hline
\end{tabular}}\par
\smallskip
\noindent \textit{Notes.} Names include R.A. and declination. W/D = Wide/Deep; WD = both. For WD, the listed ID is the Wide ID. Coordinates and photometry use the representative observation; NIR AB magnitudes include formal T-PHOT errors. SpT is provisional; $*$ = adopted subtype differs from the representative best fit; $\dagger$ in SpT = formal best-fit template only, no adopted subtype. $d_J$ is the nominal $\je$-band distance with asymmetric bounds at fixed subtype (not including subtype, contamination or multiplicity uncertainty). Inc.: 1 = inconclusive classification; 0 = plausible classification. Interest: L = promising late-T, C = relatively high-quality clean, F = relatively high-quality flagged (non-exclusive). Assoc.: P = provisional candidate association, I = inspection required, N = no association in the initial combined Q1/literature search; $m$ = additional published-counterpart candidate in the motion review, not a confirmed match. Ref.: $\dagger$ marks papers linked only through inspection/ambiguous evidence; includes catalog, discovery, subtype and motion references where available. Dashes denote missing or inapplicable values or unset flags; no identification or novelty is confirmed by this table. Deep object IDs for WD sources: E040024-463955: -600981643466654007 (representative: Deep); E040053-511143: -602202651511953310 (representative: Deep); E041358-475035: -634929736478430588 (representative: Wide).\par\smallskip
\noindent\textit{References.} (1) \citealt{CarneroRosell2019}; (2) \citealt{Meisner2020a}; (3) \citealt{Meisner2020b}; (4) \citealt{Kirkpatrick2024}; (5) \citealt{Schneider2026}; (6) \citealt{dalPonte2023}; (7) \citealt{Best2025UltracoolSheet}; (8) \citealt{ZhengGu2026}; (9) \citealt{DominguezTagle2026}; (10) \citealt{Zerjal2026}; (11) \citealt{DominguezTagle2025}; (12) \citealt{Kiwy2026}; (13) \citealt{Mace2013}; (14) \citealt{Kirkpatrick2021}; (15) \citealt{Marocco2021}; (16) \citealt{Kirkpatrick2012}; (17) \citealt{Tinney2018}; (18) \citealt{Greco2019}; (19) \citealt{Kirkpatrick2011}; (20) \citealt{Rothermich2024}.\par
\newpage
\thispagestyle{empty}\noindent\textbf{Table~\thetable\ (continued)}\hfill\thepage\par\smallskip
\noindent\makebox[\linewidth][l]{\hspace*{-.75in}
\begin{tabular}{llcrrcccccccll}
\hline\hline
Object & Euclid object ID & Survey & R.A. (deg) & Decl. (deg) & $\ye$ (mag) & $\je$ (mag) & $\he$ (mag) & SpT & $d_J$ (pc) & Inc. & Interest & Assoc. & Ref. \\
\hline
E015918-525636 & -298244988529432861 & W & 29.824499 & -52.943286 & $20.89\pm0.01$ & $20.53\pm0.01$ & $20.83\pm0.01$ & T8 & $28.7^{+6.6}_{-5.4}$ & 0 & C & P & \parbox[t]{.86in}{\raggedright 5, 8} \\
E020106-514619 & -302739059517720477 & W & 30.273906 & -51.772048 & $20.75\pm0.01$ & $20.45\pm0.01$ & $20.85\pm0.01$ & T4 & $86.1^{+19.8}_{-16.1}$ & 0 & --- & P & \parbox[t]{.86in}{\raggedright 5$^{\dagger}$, 8} \\
E020256-440320 & -307336893440556937 & W & 30.733689 & -44.055694 & $22.06\pm0.03$ & $21.63\pm0.02$ & $22.11\pm0.03$ & T3 & $155.2^{+35.8}_{-29.1}$ & 0 & --- & P & \parbox[t]{.86in}{\raggedright 9} \\
E020345-562201 & -309365245563669658 & W & 30.936525 & -56.366966 & $20.95\pm0.01$ & $20.61\pm0.01$ & $20.94\pm0.01$ & T0 & $102.7^{+23.7}_{-19.2}$ & 0 & --- & P & \parbox[t]{.86in}{\raggedright 8} \\
E020627-313621 & -316133595316058463 & W & 31.613360 & -31.605846 & $22.34\pm0.04$ & $21.65\pm0.02$ & $22.10\pm0.03$ & T5$^{\dagger}$ & --- & 1 & --- & N & --- \\
E020904-523906 & -322681435526515409 & W & 32.268144 & -52.651541 & $22.52\pm0.04$ & $21.98\pm0.02$ & $22.51\pm0.04$ & T8 & $56.1^{+12.9}_{-10.5}$ & 0 & L & N & --- \\
E021533-492312 & -338868036493865787 & W & 33.886804 & -49.386579 & $22.15\pm0.03$ & $21.75\pm0.02$ & $22.06\pm0.03$ & T5$^{\dagger}$ & --- & 1 & --- & N & --- \\
\hline
\end{tabular}}\par
\newpage
\thispagestyle{empty}\noindent\textbf{Table~\thetable\ (continued)}\hfill\thepage\par\smallskip
\noindent\makebox[\linewidth][l]{\hspace*{-.75in}\begin{tabular}{llcrrcccccccll}
\hline\hline
Object & Euclid object ID & Survey & R.A. (deg) & Decl. (deg) & $\ye$ (mag) & $\je$ (mag) & $\he$ (mag) & SpT & $d_J$ (pc) & Inc. & Interest & Assoc. & Ref. \\
\hline
E024918-630057 & -423257563630158787 & W & 42.325756 & -63.015879 & $21.68\pm0.03$ & $21.22\pm0.02$ & $21.81\pm0.03$ & T6 & $91.5^{+21.1}_{-17.1}$ & 0 & L & N & --- \\
E025223-551103 & -430976593551841786 & W & 43.097659 & -55.184179 & $21.30\pm0.01$ & $21.02\pm0.01$ & $21.41\pm0.01$ & T8 & $35.9^{+8.3}_{-6.7}$ & 0 & L & N & --- \\
E025249-383257 & -432059801385491352 & W & 43.205980 & -38.549135 & $22.48\pm0.04$ & $21.96\pm0.03$ & $22.41\pm0.04$ & T8$^{\dagger}$ & --- & 1 & --- & N & --- \\
E025347-604035 & -434462163606763711 & W & 43.446216 & -60.676371 & $22.34\pm0.04$ & $21.84\pm0.03$ & $22.20\pm0.04$ & T0$^{\dagger}$ & --- & 1 & --- & N & --- \\
E025352-614724 & -434680355617900749 & W & 43.468036 & -61.790075 & $21.26\pm0.02$ & $20.81\pm0.01$ & $21.16\pm0.01$ & T7 & $54.8^{+12.6}_{-10.3}$ & 0 & L & P & \parbox[t]{.86in}{\raggedright 8} \\
E025431-562146 & -436306500563627563 & W & 43.630650 & -56.362756 & $21.98\pm0.02$ & $21.60\pm0.02$ & $22.27\pm0.03$ & T3 & $152.7^{+35.2}_{-28.6}$ & 0 & --- & N & --- \\
E025433-513601 & -436377182516001718 & W & 43.637718 & -51.600172 & $20.97\pm0.02$ & $20.45\pm0.01$ & $20.69\pm0.01$ & T3 & $90.0^{+20.7}_{-16.9}$ & 0 & --- & P & \parbox[t]{.86in}{\raggedright 9} \\
\hline
\end{tabular}}\par
\newpage
\thispagestyle{empty}\noindent\textbf{Table~\thetable\ (continued)}\hfill\thepage\par\smallskip
\noindent\makebox[\linewidth][l]{\hspace*{-.75in}\begin{tabular}{llcrrcccccccll}
\hline\hline
Object & Euclid object ID & Survey & R.A. (deg) & Decl. (deg) & $\ye$ (mag) & $\je$ (mag) & $\he$ (mag) & SpT & $d_J$ (pc) & Inc. & Interest & Assoc. & Ref. \\
\hline
E031807-433805 & -495295108436347406 & W & 49.529511 & -43.634741 & $21.16\pm0.02$ & $20.69\pm0.02$ & $21.15\pm0.02$ & T0 & $106.4^{+24.5}_{-19.9}$ & 0 & --- & P & \parbox[t]{.86in}{\raggedright 8, 9} \\
E031937-464332 & -499053500467255652 & W & 49.905350 & -46.725565 & $22.27\pm0.03$ & $21.83\pm0.03$ & $22.37\pm0.03$ & T4$^{\dagger}$ & --- & 1 & --- & N & --- \\
E032038-525642 & -501596298529448731 & W & 50.159630 & -52.944873 & $21.80\pm0.02$ & $21.38\pm0.01$ & $21.75\pm0.02$ & T3 & $138.4^{+31.9}_{-25.9}$ & 0 & --- & P & \parbox[t]{.86in}{\raggedright 9} \\
E032122-495459 & -503415054499164022 & W & 50.341505 & -49.916402 & $22.21\pm0.03$ & $21.72\pm0.02$ & $22.33\pm0.04$ & T7$^{\dagger}$ & --- & 1 & --- & N & --- \\
E032253-265011 & -507206509268363638 & D & 50.720651 & -26.836364 & $21.46\pm0.02$ & $21.14\pm0.01$ & $21.39\pm0.02$ & T4 & $118.3^{+27.3}_{-22.1}$ & 0 & --- & P & \parbox[t]{.86in}{\raggedright 12} \\
E032338-404212 & -509084850407033494 & W & 50.908485 & -40.703349 & $21.27\pm0.02$ & $20.91\pm0.01$ & $21.15\pm0.02$ & T0 & $117.9^{+27.2}_{-22.1}$ & 0 & --- & N & --- \\
E032339-602557 & -509106119604324367 & W & 50.910612 & -60.432437 & $20.40\pm0.01$ & $19.92\pm0.01$ & $20.52\pm0.01$ & T8.5$^{*}$ & $15.3^{+3.5}_{-2.9}$ & 0 & --- & P & \parbox[t]{.86in}{\raggedright 4$^{\dagger}$, 7, 8, 14, 19} \\
\hline
\end{tabular}}\par
\newpage
\thispagestyle{empty}\noindent\textbf{Table~\thetable\ (continued)}\hfill\thepage\par\smallskip
\noindent\makebox[\linewidth][l]{\hspace*{-.75in}\begin{tabular}{llcrrcccccccll}
\hline\hline
Object & Euclid object ID & Survey & R.A. (deg) & Decl. (deg) & $\ye$ (mag) & $\je$ (mag) & $\he$ (mag) & SpT & $d_J$ (pc) & Inc. & Interest & Assoc. & Ref. \\
\hline
E035009-294100 & -575382332296833801 & W & 57.538233 & -29.683380 & $22.22\pm0.03$ & $21.63\pm0.02$ & $22.17\pm0.03$ & T4$^{\dagger}$ & --- & 1 & --- & N & --- \\
E035011-294009 & -575449743296691042 & W & 57.544974 & -29.669104 & $22.44\pm0.04$ & $21.83\pm0.02$ & $22.43\pm0.03$ & T0$^{\dagger}$ & --- & 1 & --- & N & --- \\
E035019-411354 & -575803346412316402 & W & 57.580335 & -41.231640 & $21.80\pm0.03$ & $21.56\pm0.02$ & $22.15\pm0.03$ & T4 & $143.5^{+33.1}_{-26.9}$ & 0 & --- & N & --- \\
E035111-520534 & -577937741520928956 & W & 57.793774 & -52.092896 & $22.18\pm0.04$ & $21.88\pm0.03$ & $22.22\pm0.03$ & T7$^{\dagger}$ & --- & 1 & --- & N & --- \\
E035155-345820 & -579783664349721018 & W & 57.978366 & -34.972102 & $20.55\pm0.02$ & $20.17\pm0.01$ & $20.56\pm0.01$ & T4 & $75.7^{+17.4}_{-14.2}$ & 0 & --- & P & \parbox[t]{.86in}{\raggedright 5$^{\dagger}$, 8} \\
E035224-322802 & -580990900324673145 & W & 58.099090 & -32.467315 & $22.26\pm0.03$ & $21.77\pm0.02$ & $22.25\pm0.03$ & T8 & $50.8^{+11.7}_{-9.5}$ & 0 & L & N & --- \\
E035232-484236 & -581339080487099862 & D & 58.133908 & -48.709986 & $22.12\pm0.01$ & $21.71\pm0.01$ & $21.89\pm0.01$ & T4 & $154.1^{+35.5}_{-28.8}$ & 0 & --- & P & \parbox[t]{.86in}{\raggedright 9} \\
\hline
\end{tabular}}\par
\newpage
\thispagestyle{empty}\noindent\textbf{Table~\thetable\ (continued)}\hfill\thepage\par\smallskip
\noindent\makebox[\linewidth][l]{\hspace*{-.75in}\begin{tabular}{llcrrcccccccll}
\hline\hline
Object & Euclid object ID & Survey & R.A. (deg) & Decl. (deg) & $\ye$ (mag) & $\je$ (mag) & $\he$ (mag) & SpT & $d_J$ (pc) & Inc. & Interest & Assoc. & Ref. \\
\hline
E041023-184411 & -625940095187362705 & W & 62.594010 & -18.736271 & $22.25\pm0.04$ & $21.77\pm0.02$ & $22.33\pm0.03$ & T7 & $85.1^{+19.6}_{-16.0}$ & 0 & --- & N & --- \\
E041257-331902 & -632364151333173315 & W & 63.236415 & -33.317332 & $22.04\pm0.02$ & $21.71\pm0.02$ & $21.99\pm0.02$ & T2 & $163.8^{+37.8}_{-30.7}$ & 0 & --- & P & \parbox[t]{.86in}{\raggedright 9} \\
E041316-301817 & -633181850303046763 & W & 63.318185 & -30.304676 & $21.40\pm0.03$ & $21.00\pm0.02$ & $21.21\pm0.02$ & T2 & $117.9^{+27.2}_{-22.1}$ & 0 & --- & N & --- \\
E041332-642856 & -633853572644821810 & W & 63.385357 & -64.482181 & $20.20\pm0.01$ & $19.66\pm0.01$ & $20.27\pm0.01$ & T8 & --- & 0 & F & I & \parbox[t]{.86in}{\raggedright 5$^{\dagger}$} \\
E041358-475035 & -634929793478430728 & WD & 63.492979 & -47.843073 & $21.99\pm0.04$ & $21.37\pm0.02$ & $21.87\pm0.03$ & T9$^{*}$ & $19.6^{+4.5}_{-3.7}$ & 0 & F & P & \parbox[t]{.86in}{\raggedright 4$^{\dagger}$, 7, 13, 14} \\
E041410-355324 & -635411802358899875 & W & 63.541180 & -35.889988 & $22.30\pm0.04$ & $21.72\pm0.03$ & $22.57\pm0.04$ & T8 & $49.6^{+11.4}_{-9.3}$ & 0 & L & N & --- \\
E041413-654718 & -635522497657882053 & W & 63.552250 & -65.788205 & $22.13\pm0.03$ & $21.49\pm0.02$ & $21.98\pm0.03$ & T9 & $20.7^{+4.8}_{-3.9}$ & 0 & --- & N & --- \\
\hline
\end{tabular}}\par
\newpage
\thispagestyle{empty}\noindent\textbf{Table~\thetable\ (continued)}\hfill\thepage\par\smallskip
\noindent\makebox[\linewidth][l]{\hspace*{-.75in}\begin{tabular}{llcrrcccccccll}
\hline\hline
Object & Euclid object ID & Survey & R.A. (deg) & Decl. (deg) & $\ye$ (mag) & $\je$ (mag) & $\he$ (mag) & SpT & $d_J$ (pc) & Inc. & Interest & Assoc. & Ref. \\
\hline
E043044-583354 & -676816587585650265 & W & 67.681659 & -58.565027 & $21.25\pm0.02$ & $21.10\pm0.02$ & $21.21\pm0.02$ & T5 & $105.2^{+24.2}_{-19.7}$ & 0 & --- & P & \parbox[t]{.86in}{\raggedright 9} \\
E043214-380352 & -680589303380645400 & W & 68.058930 & -38.064540 & $19.94\pm0.01$ & $19.50\pm0.01$ & $19.92\pm0.01$ & T4 & $55.7^{+12.8}_{-10.4}$ & 0 & F & I & \parbox[t]{.86in}{\raggedright 5$^{\dagger}$} \\
E043256-213415 & -682351697215708346 & W & 68.235170 & -21.570835 & $21.76\pm0.03$ & $21.32\pm0.02$ & $21.64\pm0.02$ & T2 & $137.1^{+31.6}_{-25.7}$ & 0 & --- & P & \parbox[t]{.86in}{\raggedright 8, 9} \\
E043307-460239 & -682783762460440954 & W & 68.278376 & -46.044095 & $20.33\pm0.01$ & $20.02\pm0.01$ & $20.20\pm0.01$ & T4 & $70.6^{+16.3}_{-13.2}$ & 0 & --- & P & \parbox[t]{.86in}{\raggedright 1, 6, 8, 9} \\
E043335-392703 & -683977564394507843 & W & 68.397756 & -39.450784 & $20.10\pm0.01$ & $19.82\pm0.01$ & $20.02\pm0.01$ & T2 & $68.5^{+15.8}_{-12.8}$ & 0 & --- & N & --- \\
E043350-290201 & -684601436290335826 & W & 68.460144 & -29.033583 & $21.85\pm0.03$ & $21.56\pm0.02$ & $21.72\pm0.02$ & T0 & $158.4^{+36.5}_{-29.7}$ & 0 & --- & N & --- \\
E043351-644044 & -684608363646789407 & W & 68.460836 & -64.678941 & $21.89\pm0.03$ & $21.53\pm0.02$ & $21.72\pm0.03$ & T0 & $156.5^{+36.1}_{-29.3}$ & 0 & --- & N & --- \\
\hline
\end{tabular}}\par
\newpage
\thispagestyle{empty}\noindent\textbf{Table~\thetable\ (continued)}\hfill\thepage\par\smallskip
\noindent\makebox[\linewidth][l]{\hspace*{-.75in}\begin{tabular}{llcrrcccccccll}
\hline\hline
Object & Euclid object ID & Survey & R.A. (deg) & Decl. (deg) & $\ye$ (mag) & $\je$ (mag) & $\he$ (mag) & SpT & $d_J$ (pc) & Inc. & Interest & Assoc. & Ref. \\
\hline
E045127-544155 & -728614606546986428 & W & 72.861461 & -54.698643 & $19.89\pm0.01$ & $19.38\pm0.01$ & $19.65\pm0.01$ & T4 & $52.5^{+12.1}_{-9.8}$ & 0 & --- & I & \parbox[t]{.86in}{\raggedright 1$^{\dagger}$} \\
E045319-435415 & -733305982439042205 & W & 73.330598 & -43.904221 & $20.07\pm0.01$ & $19.65\pm0.01$ & $20.17\pm0.02$ & T0 & $65.8^{+15.2}_{-12.3}$ & 0 & --- & P & \parbox[t]{.86in}{\raggedright 6, 9} \\
E045347-383958 & -734470740386661100 & W & 73.447074 & -38.666110 & $22.38\pm0.04$ & $21.87\pm0.02$ & $22.55\pm0.03$ & T7$^{\dagger}$ & --- & 1 & --- & N & --- \\
E045703-465733 & -742606908469591414 & W & 74.260691 & -46.959141 & $22.01\pm0.03$ & $21.60\pm0.02$ & $22.00\pm0.03$ & T6 & $109.0^{+25.1}_{-20.4}$ & 0 & --- & N & --- \\
E045724-350655 & -743490713351152189 & W & 74.349071 & -35.115219 & $20.00\pm0.01$ & $19.69\pm0.01$ & $20.11\pm0.01$ & T2 & $64.7^{+14.9}_{-12.1}$ & 0 & --- & P & \parbox[t]{.86in}{\raggedright 5, 8} \\
E045751-420008 & -744614167420023110 & W & 74.461417 & -42.002311 & $20.76\pm0.02$ & $20.46\pm0.01$ & $20.60\pm0.01$ & T2 & $92.1^{+21.2}_{-17.2}$ & 0 & --- & P & \parbox[t]{.86in}{\raggedright 8} \\
E045802-505843 & -745072127509787320 & W & 74.507213 & -50.978732 & $22.55\pm0.03$ & $22.10\pm0.02$ & $22.37\pm0.03$ & T3$^{\dagger}$ & --- & 1 & --- & N & --- \\
\hline
\end{tabular}}\par
\newpage
\thispagestyle{empty}\noindent\textbf{Table~\thetable\ (continued)}\hfill\thepage\par\smallskip
\noindent\makebox[\linewidth][l]{\hspace*{-.75in}\begin{tabular}{llcrrcccccccll}
\hline\hline
Object & Euclid object ID & Survey & R.A. (deg) & Decl. (deg) & $\ye$ (mag) & $\je$ (mag) & $\he$ (mag) & SpT & $d_J$ (pc) & Inc. & Interest & Assoc. & Ref. \\
\hline
E052059-331954 & -802462390333316679 & W & 80.246239 & -33.331668 & $20.66\pm0.01$ & $20.27\pm0.01$ & $20.53\pm0.01$ & T4 & $79.2^{+18.2}_{-14.8}$ & 0 & --- & P & \parbox[t]{.86in}{\raggedright 9} \\
E052247-472545 & -806955351474291574 & W & 80.695535 & -47.429157 & $22.02\pm0.03$ & $21.43\pm0.02$ & $21.75\pm0.03$ & T4 & $135.3^{+31.2}_{-25.3}$ & 0 & --- & P & \parbox[t]{.86in}{\raggedright 9} \\
E052356-515225 & -809818668518737202 & W & 80.981867 & -51.873720 & $21.56\pm0.03$ & $21.10\pm0.02$ & $21.40\pm0.03$ & T9 & --- & 0 & --- & N & --- \\
E052413-534731 & -810554531537920030 & W & 81.055453 & -53.792003 & $21.17\pm0.02$ & $20.77\pm0.02$ & $20.94\pm0.02$ & T0 & $110.3^{+25.4}_{-20.7}$ & 0 & --- & N & --- \\
E052459-410501 & -812460866410837302 & W & 81.246087 & -41.083730 & $22.42\pm0.03$ & $21.87\pm0.02$ & $22.64\pm0.04$ & T3$^{\dagger}$ & --- & 1 & --- & N & --- \\
E052510-264017 & -812928546266713061 & W & 81.292855 & -26.671306 & $22.12\pm0.03$ & $21.77\pm0.03$ & $22.02\pm0.03$ & T8 & $50.8^{+11.7}_{-9.5}$ & 0 & --- & N & --- \\
E052702-410426 & -817589759410739007 & W & 81.758976 & -41.073901 & $21.88\pm0.03$ & $21.52\pm0.02$ & $22.16\pm0.03$ & T4 & $141.2^{+32.6}_{-26.5}$ & 0 & --- & P & \parbox[t]{.86in}{\raggedright 9} \\
\hline
\end{tabular}}\par
\newpage
\thispagestyle{empty}\noindent\textbf{Table~\thetable\ (continued)}\hfill\thepage\par\smallskip
\noindent\makebox[\linewidth][l]{\hspace*{-.75in}\begin{tabular}{llcrrcccccccll}
\hline\hline
Object & Euclid object ID & Survey & R.A. (deg) & Decl. (deg) & $\ye$ (mag) & $\je$ (mag) & $\he$ (mag) & SpT & $d_J$ (pc) & Inc. & Interest & Assoc. & Ref. \\
\hline
E085256+665835 & 1332315038669764064 & W & 133.231504 & 66.976406 & $20.71\pm0.01$ & $20.39\pm0.01$ & $20.86\pm0.01$ & T4 & $83.8^{+19.3}_{-15.7}$ & 0 & --- & N & --- \\
E091555+684531 & 1389795110687586810 & W & 138.979511 & 68.758681 & $22.34\pm0.03$ & $22.09\pm0.02$ & $22.60\pm0.03$ & T7 & $98.8^{+22.8}_{-18.5}$ & 0 & --- & N & --- \\
E092715+730333 & 1418135090730592693 & W & 141.813509 & 73.059269 & $22.50\pm0.04$ & $21.97\pm0.03$ & $22.09\pm0.03$ & T9 & $25.8^{+6.0}_{-4.8}$ & 0 & --- & N & --- \\
E093634+732058 & 1441424789733493096 & W & 144.142479 & 73.349310 & $21.46\pm0.02$ & $21.02\pm0.01$ & $21.20\pm0.02$ & T0 & $123.5^{+28.5}_{-23.1}$ & 0 & --- & N & --- \\
E093957+634646 & 1449886950637794740 & W & 144.988695 & 63.779474 & $21.75\pm0.03$ & $21.32\pm0.02$ & $21.88\pm0.03$ & T7$^{\dagger}$ & --- & 1 & --- & N & --- \\
E094835+692623 & 1471461035694397302 & W & 147.146104 & 69.439730 & $22.86\pm0.04$ & $22.13\pm0.03$ & $22.69\pm0.04$ & T0$^{\dagger}$ & --- & 1 & --- & N & --- \\
E094915+651040 & 1473144232651778546 & W & 147.314423 & 65.177855 & $20.33\pm0.01$ & $19.88\pm0.01$ & $20.33\pm0.01$ & T4 & $66.1^{+15.2}_{-12.4}$ & 0 & --- & P & \parbox[t]{.86in}{\raggedright 8, 9} \\
\hline
\end{tabular}}\par
\newpage
\thispagestyle{empty}\noindent\textbf{Table~\thetable\ (continued)}\hfill\thepage\par\smallskip
\noindent\makebox[\linewidth][l]{\hspace*{-.75in}\begin{tabular}{llcrrcccccccll}
\hline\hline
Object & Euclid object ID & Survey & R.A. (deg) & Decl. (deg) & $\ye$ (mag) & $\je$ (mag) & $\he$ (mag) & SpT & $d_J$ (pc) & Inc. & Interest & Assoc. & Ref. \\
\hline
E130115+685823 & 1953114170689730930 & W & 195.311417 & 68.973093 & $22.36\pm0.04$ & $22.03\pm0.02$ & $22.25\pm0.03$ & T4 & $178.0^{+41.0}_{-33.3}$ & 0 & --- & P & \parbox[t]{.86in}{\raggedright 8} \\
E132328+682340 & 2008680771683945219 & W & 200.868077 & 68.394522 & $21.81\pm0.02$ & $21.35\pm0.02$ & $21.85\pm0.02$ & T8 & $41.9^{+9.7}_{-7.9}$ & 0 & L & N & --- \\
E132746+773444 & 2019398998775787994 & W & 201.939900 & 77.578799 & $22.25\pm0.03$ & $21.89\pm0.02$ & $22.33\pm0.03$ & T2 & $178.0^{+41.0}_{-33.3}$ & 0 & --- & P & \parbox[t]{.86in}{\raggedright 9} \\
E132954+681723 & 2024762887682898295 & W & 202.476289 & 68.289830 & $21.19\pm0.02$ & $20.72\pm0.01$ & $21.32\pm0.02$ & T8 & $31.3^{+7.2}_{-5.9}$ & 0 & L & P & \parbox[t]{.86in}{\raggedright 9} \\
E133356+702512 & 2034816963704201102 & W & 203.481696 & 70.420110 & $21.80\pm0.02$ & $21.29\pm0.01$ & $21.46\pm0.01$ & T4 & $126.9^{+29.2}_{-23.8}$ & 0 & --- & P & \parbox[t]{.86in}{\raggedright 8, 9} \\
E133934+695516 & 2048924199699209901 & W & 204.892420 & 69.920990 & $20.66\pm0.01$ & $20.38\pm0.01$ & $20.53\pm0.01$ & T5 & $75.4^{+17.4}_{-14.1}$ & 0 & C & P & \parbox[t]{.86in}{\raggedright 9} \\
E134227+765249 & 2056141025768804068 & W & 205.614103 & 76.880407 & $21.87\pm0.03$ & $21.54\pm0.02$ & $22.07\pm0.03$ & T3 & $149.0^{+34.4}_{-27.9}$ & 0 & --- & N & --- \\
\hline
\end{tabular}}\par
\newpage
\thispagestyle{empty}\noindent\textbf{Table~\thetable\ (continued)}\hfill\thepage\par\smallskip
\noindent\makebox[\linewidth][l]{\hspace*{-.75in}\begin{tabular}{llcrrcccccccll}
\hline\hline
Object & Euclid object ID & Survey & R.A. (deg) & Decl. (deg) & $\ye$ (mag) & $\je$ (mag) & $\he$ (mag) & SpT & $d_J$ (pc) & Inc. & Interest & Assoc. & Ref. \\
\hline
E172333+562550 & 2608881605564304723 & W & 260.888161 & 56.430472 & $20.70\pm0.02$ & $20.34\pm0.01$ & $20.56\pm0.01$ & T4 & $82.0^{+18.9}_{-15.3}$ & 0 & --- & P & \parbox[t]{.86in}{\raggedright 8, 9} \\
E172605+585045 & 2615220886588459038 & W & 261.522089 & 58.845904 & $21.57\pm0.02$ & $21.16\pm0.01$ & $21.35\pm0.02$ & T6 & $89.3^{+20.6}_{-16.7}$ & 0 & L & P & \parbox[t]{.86in}{\raggedright 8} \\
E172759+611517 & 2619950408612548311 & W & 261.995041 & 61.254831 & $22.61\pm0.04$ & $22.32\pm0.03$ & $22.56\pm0.04$ & T0 & $224.8^{+51.9}_{-42.2}$ & 0 & --- & N & --- \\
E172850+654722 & 2622064096657893464 & D & 262.206410 & 65.789346 & $21.65\pm0.03$ & $21.13\pm0.02$ & $21.65\pm0.02$ & T8 & $37.8^{+8.7}_{-7.1}$ & 0 & L & P & \parbox[t]{.86in}{\raggedright 9} \\
E173140+604447 & 2629153649607464005 & W & 262.915365 & 60.746401 & $22.36\pm0.03$ & $21.77\pm0.03$ & $22.19\pm0.03$ & T3 & $165.0^{+38.1}_{-30.9}$ & 0 & --- & N & --- \\
E173202+611038 & 2630080183611772575 & W & 263.008018 & 61.177258 & $22.08\pm0.03$ & $21.83\pm0.03$ & $22.13\pm0.03$ & T4 & $162.4^{+37.5}_{-30.4}$ & 0 & --- & N & --- \\
E173553+591205 & 2639706574592014178 & W & 263.970657 & 59.201418 & $20.97\pm0.02$ & $20.59\pm0.01$ & $21.00\pm0.01$ & T4 & $91.8^{+21.1}_{-17.2}$ & 0 & --- & P & \parbox[t]{.86in}{\raggedright 9} \\
\hline
\end{tabular}}\par
\endgroup

		\clearpage
	\end{landscape}
	\makeatletter
	\let\LS@rot\@undefined
	\makeatother
	\linenumbers
	\clearpage
	\twocolumngrid
	\bibliographystyle{aasjournalv7}
	\bibliography{references}
\end{document}